\documentclass{iopjournal}

\usepackage{amsmath} 
\usepackage{booktabs} 
\usepackage{amsmath,amsfonts}
\usepackage[nocompress]{cite}
\begin{document}

\articletype{Paper} 

\title{A Synthetic-Diagnostic Framework and Neural Network for Local Plasma Profile Reconstruction from X-Ray Crystal Spectra: Validation on EAST}

\author{Zichao Lin$^1$, et al}

\affil{$^1$Institute of Plasma Physics, HFIPS, Chinese Academy of Sciences, Hefei 230031, China}


\begin{abstract}
X-ray crystal spectra combine emission from different radii along
each line of sight (LOS), so reconstruction of a local ion-temperature
\(T_i\) profile requires an inversion. A synthetic diagnostic for
the EAST combines
argon transport, local emission and a ray-traced instrument response
to generate detector spectra from prescribed plasma profiles. A neural-network surrogate
approximates this forward calculation during Bayesian sampling. In a
zero-rotation synthetic benchmark, the surrogate and the full forward
model yield similar posterior mean\(T_i\) profiles,
and the full-model mean follows the prescribed core \(T_i\) more closely
than Abel inversion.
For direct inversion, the synthetic spectra and their generating profiles
provide training pairs for a convolutional neural network that
reconstructs local profiles from each spectrum and the corresponding
plasma boundary.On 5,200 held-out synthetic realizations, the network reconstructs the
local \(T_i\), toroidal velocity (\(V_t\)), electron temperature
(\(T_e\)), and line-integrated ion
temperature (LineTi) profiles with \(R^2\) values of 0.9944, 0.9895, 0.9814, and 0.9988,
respectively. On 756 experimental spectra
from 338 EAST discharges, the frozen network gives \(R^2 = 0.8682\)
and a RMSE of \(289.5\,\mathrm{eV}\) relative to
Abel-inverted \(T_i\) profiles.However,
the network tends to underestimate \(T_e\) on experimental spectra. A cubic calibration
based on 662 separate discharges with ECE measured results reduces the peak \(T_e\) RMSE
by 20\% on 157 held-out discharges, from \(1.369\) to
\(1.092\,\mathrm{keV}\), although the profile RMSE over
\(\rho \leq 0.65\) increases from \(0.716\) to \(0.808\,\mathrm{keV}\).
On the same 756 EAST spectra, the same calibration reduces the
RMSE between the \(T_e\) profiles from the two
networks by 42\%, from \(1.108\) to \(0.645\,\mathrm{keV}\), when an
earlier argon-spectrum network serves as the reference. A controlled
scan of 600 synthetic spectra shows that peak \(T_e\) inference is more
sensitive to argon transport than on-axis \(T_i\) inference. At fixed
plasma profiles and viewing geometry, increasing the argon diffusivity
from \(0.1\) to \(2\,\mathrm{m^2\,s^{-1}}\) raises the uncalibrated
peak \(T_e\) RMSE from \(0.503\) to \(3.277\,\mathrm{keV}\), while the
on-axis \(T_i\) RMSE changes from \(0.310\) to \(0.343\,\mathrm{keV}\).

\end{abstract}

\section{Introduction}
Radial profiles of temperature and toroidal rotation are needed to
study transport and optimize operation in magnetically confined plasmas
\cite{Loarte2025, Imbeaux2015}. On the EAST, the tangential x-ray crystal spectrometer (TXCS) records
the resonance line and nearby satellite lines of helium-like argon
along multiple lines of sight (LOSs) \cite{reinke2012xics,wang2011txcs,Lyu2016}.
Thermal Doppler broadening and Doppler shifts carry information about the
ion temperature \(T_i\) and the velocity projected along each LOS.
The electron temperature \(T_e\) affects the charge-state distribution
and the relative line intensities. Each measured spectrum combines
emission from regions with different temperatures, rotation velocities and
emissivities. A Voigt fit to the integrated line therefore gives an
effective line-integrated temperature. A local profile requires an inversion
that accounts for the viewing geometry and the distribution of emission.

The Abel-based method developed for EAST uses a reconstructed magnetic
equilibrium to calculate the path length of each LOS through a set of
radial zones. It first reconstructs the argon emissivity and then uses
that emissivity and the viewing geometry to infer local \(T_i\) and
toroidal velocity, accounting for broadening from spatial variations
in the projected flow \cite{lin2023inversion}. The reconstruction
depends on the accuracy of the fitted line-integrated quantities and the equilibrium
geometry. Errors in the reconstructed emissivity also propagate into
the subsequent temperature and velocity estimates. Finite viewing
coverage limits the radial structure that can be resolved. The use of
fitted line-integrated quantities further reduces the spectral information
available to the inversion \cite{reinke2012xics,lin2023inversion}.

Neural networks offer a way to process XCS measurements in a single
pass and estimate line-integrated quantities or local profiles.
Previous study  trained line-integrated and local \(T_i\) targets
from non-linear fitting and Abel inversion, and
convolutional neural networks (CNNs) to infer \(T_e\) profiles from
experimental argon and tungsten spectra for TXCS on EAST~\cite{lin2024prediction,lin2025electron}. The models use electron
cyclotron emission (ECE) profiles as training references. Both studies
rely on experimental data for supervised training. Before plasma
operation on a future device such as ITER, spectra from the new
instrument and the corresponding experimental profile references
are unavailable. Differences in viewing geometry,
instrument response and emitting species also limit direct reuse of
training data from existing devices \cite{Mazon2025, pablant2024synthetic}.

A physics-based forward model supports the development of diagnostic
algorithms before these experimental data become available. For a
specified set of plasma profiles and a magnetic equilibrium, the model
calculates impurity emission and maps it through the spectrometer
response to detector spectra. The input profiles then provide labels for supervised
training. Forward models for the ITER core-XCS
link plasma emission and optical design to expected detector signals
\cite{jin2025xrsa}.
Using this approach for inverse-model development also makes it possible
to vary an assumption such as impurity diffusivity while keeping the
temperature profiles fixed. Tests on an operating device use measured
spectra and experimental profile references to assess how well the
synthetic training transfers.

In fusion diagnostics, forward models have been used to generate synthetic signals for training, optimizing, and evaluating diagnostic inference algorithms \cite{Ronchi2008,Clayton2013,Kwak2026}. For main-ion charge-exchange
spectroscopy on DIII-D, the MICEFIT spectral model generates training
spectra for direct estimation of spectral parameters
\cite{haskey2026machine}.For imaging x-ray crystal spectroscopy at Wendelstein 7-X, the Minerva
forward model generates synthetic training images from temperature
and argon ion density profiles that follow Gaussian-process priors.
Separate networks approximate the Bayesian \(T_i\) and \(T_e\)
profiles from Minerva. The synthetic training set and the comparison
with full Bayesian inversions of measured images both use one
magnetic configuration \cite{pavone2019neural}.

The present study tests whether a network trained on synthetic spectra
can reconstruct local \(T_i\) profiles from experimental EAST TXCS
measurements. For prescribed plasma profiles and a corresponding
magnetic equilibrium, the forward model generates detector spectra by
combining argon charge-state profiles from STRAHL, local line and
continuum emission, and a ray-traced TXCS response
\cite{dux2006strahl,jin2025xrsa}. A zero-rotation synthetic case
provides a benchmark for comparing Bayesian and Abel reconstructions
against a known \(T_i\) profile and for assessing a neural-network
surrogate of the forward model during Bayesian sampling.
For direct inversion, a CNN takes each synthetic spectrum and the
corresponding last closed flux surface (LCFS) as inputs. The prescribed
\(T_i\), \(T_e\), and \(V_t\) profiles supply the local training targets,
while Voigt fits to the synthetic spectra provide the effective
line-integrated ion temperature (LineTi) for each LOS. On experimental
EAST spectra, local \(T_i\) profiles from Abel inversion of the same
TXCS measurements serve as the reference. A subset of discharges held
out from test-time adaptation provides a comparison of the frozen and
adapted networks.

Section~\ref{sec:forward_east} describes the synthetic diagnostic and its
forward-model tests. Section~\ref{sec:3} presents the Bayesian inversion
and its forward surrogate. Section~\ref{sec:cnn} describes the neural
inversion and its synthetic and experimental evaluations.
Section~\ref{sec:conclusions} summarizes the results.

\section{Forward model and adaptation to EAST}
\label{sec:forward_east}

\subsection{Forward-model framework}

\begin{figure}[!htb]
\centering
\includegraphics[width=\linewidth]{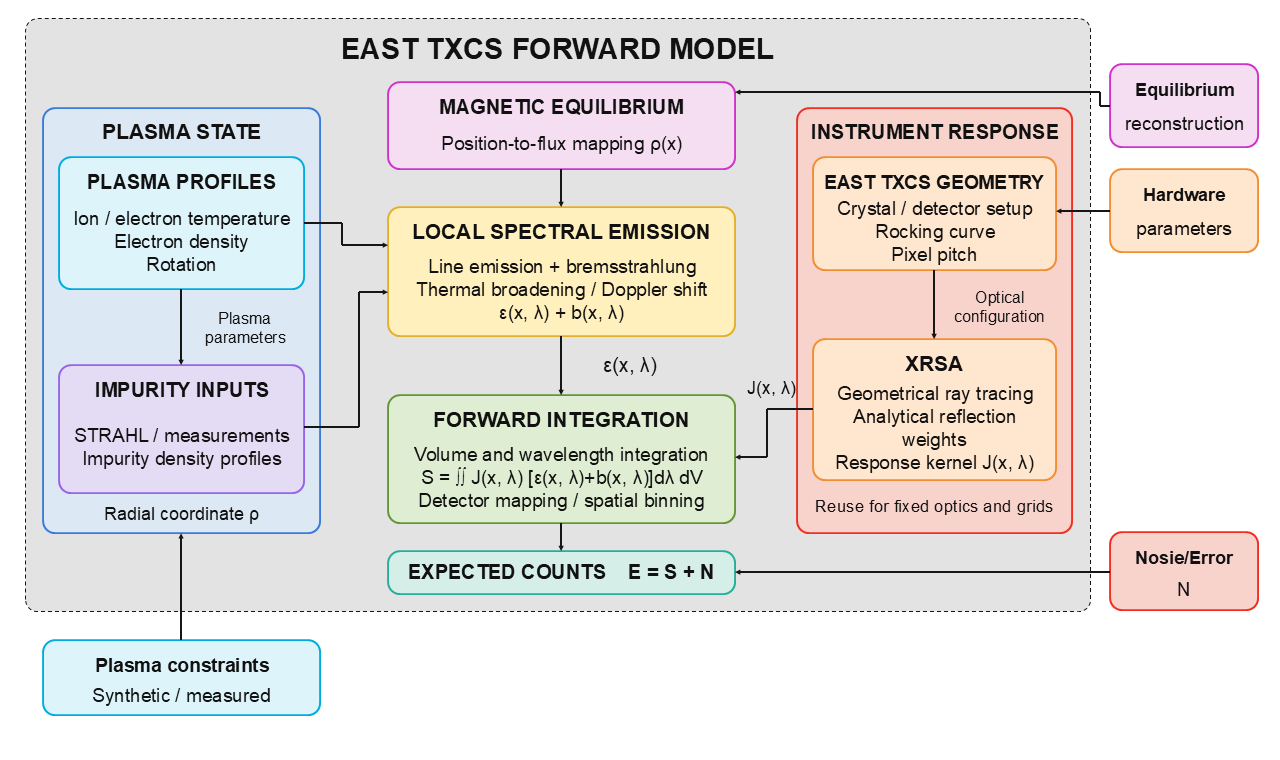}
\caption{Schematic of the EAST TXCS forward model.}
\label{fig:forward_model}
\end{figure}

Figure~\ref{fig:forward_model} summarizes the forward model used to predict the EAST TXCS detector signal. The calculation comprises two branches: the evaluation of local plasma emission and the construction of the instrumental response. These branches are combined through spatial and wavelength integration to obtain the expected detector counts. The plasma state is specified by radial profiles of ion temperature, electron temperature, electron density, impurity density, and rotation. An equilibrium reconstruction provides the mapping $\mathbf{x}\mapsto\rho(\mathbf{x})$, where $\rho$ denotes the normalized poloidal-flux radial coordinate, allowing these profiles to be evaluated at each sampled position.

The local source spectrum is expressed as the sum of the line emissivity $\varepsilon(\mathbf{x},\lambda)$ and the continuum emissivity $b(\mathbf{x},\lambda)$. For an optically thin plasma, the expected number of counts in spectral pixel $p$ of spatial channel $c$ is
\begin{equation}
E_{cp}
= \int \int
J_{cp}(\mathbf{x},\lambda)
\left[
\varepsilon(\mathbf{x},\lambda)
+ b(\mathbf{x},\lambda)
\right]
\,\mathrm{d}\lambda\,\mathrm{d}V,
\label{eq:mu_cp}
\end{equation}
where $V$ is the sampled emitting volume and $\lambda$ is the modelled wavelength interval. Both emissivities are defined locally, before the radiation is mapped onto the detector, and therefore carry no detector pixel indices. The response kernel $J_{cp}$ accounts for geometric acceptance, crystal reflectivity, and detector mapping, including the spatial binning that defines channel $c$. After discretization in position and wavelength, the response kernel defines an instrumental matrix that can be precomputed and reused for different plasma-profile realizations, provided that the optical configuration, spatial and wavelength grids, and detector binning remain fixed. Variations in the plasma profiles modify the source spectrum, whereas changes in the optical configuration require an updated response. This separation avoids repeated geometric calculations during synthetic-data generation and posterior sampling: the local line and bremsstrahlung emissivities are evaluated for each profile realization and combined with the precomputed response using Eq.~\eqref{eq:mu_cp}.

\subsection{EAST TXCS geometry and instrumental response}

The X-Ray Simulation Analysis (XRSA) code uses the EAST TXCS optical
geometry, crystal properties, and detector characteristics to calculate
the instrument response as a function of source position and wavelength\cite{jin2025xrsa}.For a distributed source, XRSA traces rays through
the crystal optics to the detector and weights each contribution by the
accepted solid angle and the crystal reflectivity. The crystal rocking
curve gives the reflectivity as a function of angular deviation from
the Bragg condition. For each source position and wavelength, the
weighted rays reaching each detector pixel define its response.

\begin{figure}[!htb]
\centering
\includegraphics[width=\linewidth]{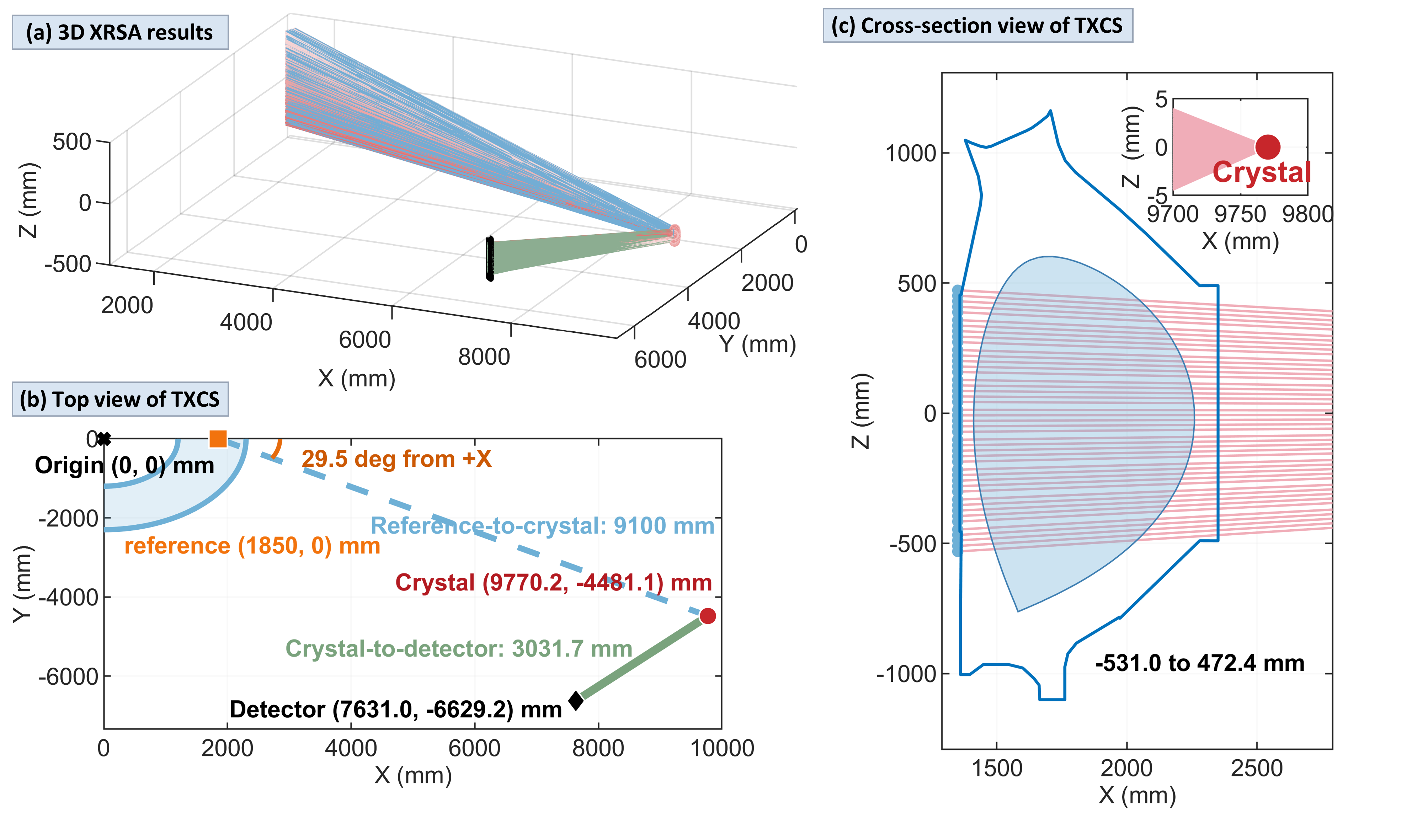}
\caption{EAST TXCS geometry used in the XRSA simulation. (a) Three-dimensional arrangement of the source, crystal, and detector, with representative ray paths. (b) Top view showing the reference point, crystal and detector positions, and optical-path distances. (c) Viewing LOSs projected onto the plasma cross-section; the inset shows the region near the crystal.}
\label{fig:east_geometry}
\end{figure}

For the EAST TXCS configuration considered here, the calculation uses a single crystal reflection, with the source, crystal, and detector defined in a common coordinate system. Figure~\ref{fig:east_geometry} shows the three-dimensional ray geometry, the top view of the optical arrangement, and the viewing LOSs in a plasma cross-section. The top view places the crystal at $(X,Y)=(9770.2,-4481.1)\,\mathrm{mm}$ and the detector at $(7631.0,-6629.2)\,\mathrm{mm}$. The reference point is located at $(1850,0)\,\mathrm{mm}$, with a reference-to-crystal distance of approximately $9100\,\mathrm{mm}$ and a crystal--detector distance of $3031.7\,\mathrm{mm}$. These geometric quantities, together with the crystal curvature, aperture, detector orientation, and pixel pitch, determine the mapping between wavelength, detector position, and the sampled plasma region.

The principal crystal, detector, and source parameters are summarized in Table~\ref{tab:system_parameters}. The crystal is spherically bent, with a clear aperture diameter of $100\,\mathrm{mm}$ and a radius of curvature of $3750\,\mathrm{mm}$. The detector consists of nine PILATUS modules with a pixel pitch of $172\,\mu\mathrm{m}$ in both directions. For the optical simulation, the source is represented by an emitting slab with the dimensions listed in the table.

\begin{table}[!htb]
\centering
\caption{Main crystal, detector, and source parameters used in the EAST TXCS simulation.}
\label{tab:system_parameters}
\begin{tabular}{lll}
\toprule
Component & Parameter & Value \\
\midrule
Crystal
 & Geometry & Spherically bent \\
 & Effective diameter & $100\,\mathrm{mm}$ \\
 & Radius of curvature & $3750\,\mathrm{mm}$ \\
 & $2d$ & $4.913\,\mathrm{\AA}$ \\
\midrule
Detector
 & Type & PILATUS 900K \\
 & Pixel size & $172 \times 172\,\mu\mathrm{m}^{2}$ \\
 & Array dimensions & $487 \times 1891$ \\
 & Crystal--detector distance & $3031.7\,\mathrm{mm}$ \\
\midrule
Source
 & Width $\times$ height & $200 \times 750\,\mathrm{mm}^{2}$ \\
\bottomrule
\end{tabular}

\smallskip
\begin{minipage}{0.95\linewidth}
\end{minipage}
\end{table}

\begin{figure}[!htb]
\centering
\includegraphics[width=8cm]{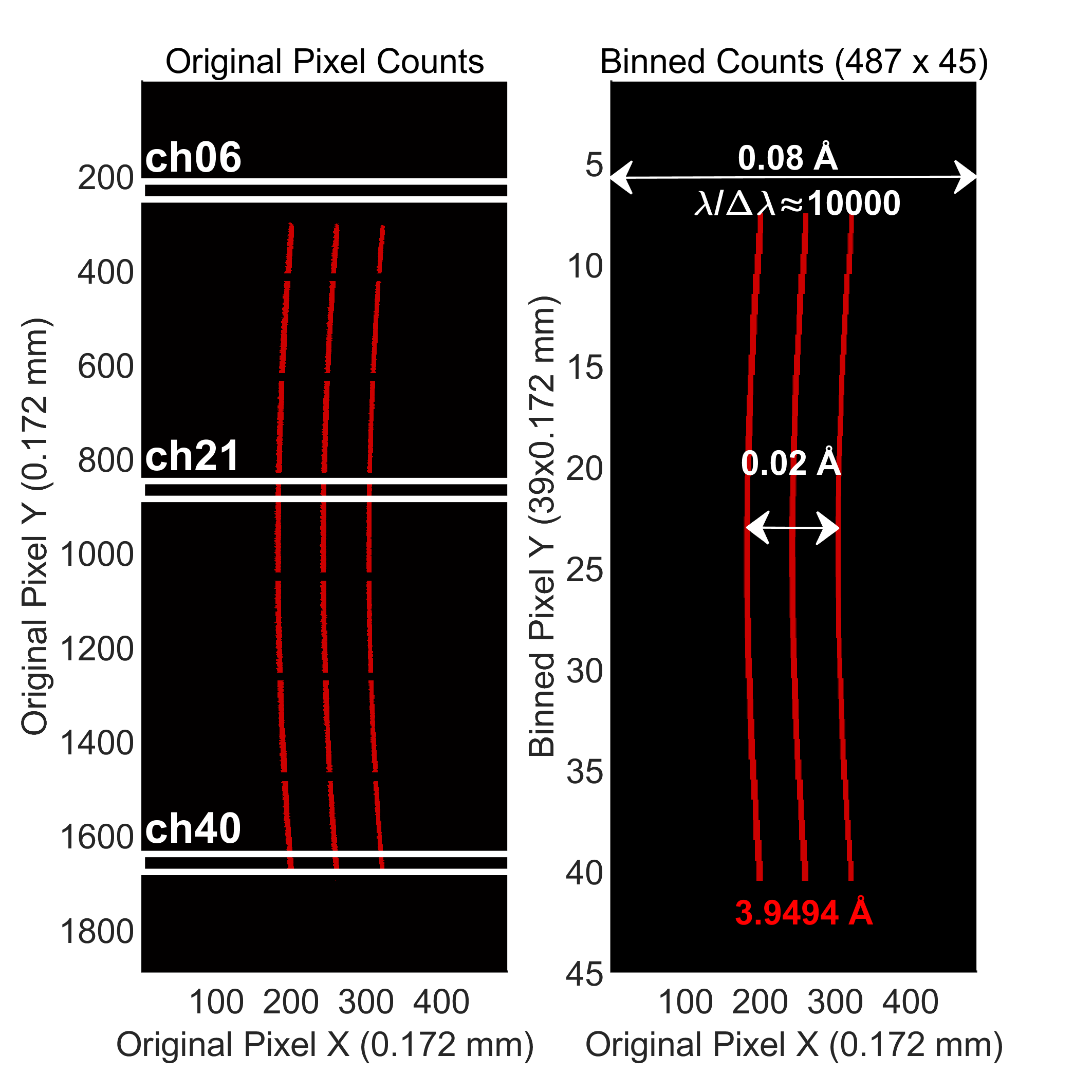}
\caption{Simulated EAST TXCS detector-plane patterns. Left: the unbinned detector image, showing curved spectral traces and intermodule gaps; the horizontal markers identify selected spatial channels. Right: the image after spatial binning into 45 channels, retaining 487 pixels along the spectral direction.}
\label{fig:east_detector}
\end{figure}

Figure~\ref{fig:east_detector} shows the simulated detector-plane patterns before and after spatial binning. After gap exclusion, each of the 45 spatial channels contains 39 detector pixels. The curved line traces demonstrate that the wavelength-to-pixel mapping varies with spatial position.

The displayed wavelength coverage is approximately $0.08\,\mathrm{\AA}$. Taking this interval to span the 487-pixel spectral axis, whose nominal width is $487\times0.172=83.764\,\mathrm{mm}$, gives an average wavelength dispersion of
\begin{equation}
\left\langle\frac{\mathrm{d}\lambda}{\mathrm{d}s}\right\rangle
\simeq 0.955\,\mathrm{m\AA\,mm^{-1}},
\qquad
\langle\delta\lambda_{\mathrm{pix}}\rangle
\simeq 0.164\,\mathrm{m\AA\,pixel^{-1}},
\label{eq:east_dispersion}
\end{equation}
where $s$ is distance along the detector spectral direction. And these calculated results are consist with experimental results $\langle\delta\lambda_{\mathrm{pix,ex}}\rangle\simeq 0.167\,\mathrm{m\AA\,pixel^{-1}}$. Near $3.9494\,\mathrm{\AA}$, the central spectral line has a mean full width at half maximum (FWHM) of $\langle\Delta\lambda\rangle \approx 4\times10^{-4}\,\mathrm{\AA}$ across the effective channels, with a mean spectral resolving power of $\langle\lambda/\Delta\lambda\rangle \approx 10^4$.

\subsection{Synthetic plasma-profile generation}
\label{sec:synthetic_profiles}

Synthetic electron-density, electron-temperature, ion-temperature,
and rotation profiles are generated to provide the plasma inputs
required by the forward model. Each realization contains
$n_e(\rho)$, $T_e(\rho)$, $T_i(\rho)$, and $V_t(\rho)$ on a common
101-point radial grid, $\rho_j=0.01j$, $j=0,\ldots,100$.
The generator combines prescribed central and edge values with
smooth random variations, edge-pedestal-like shapes, and optional
steep internal-gradient features resembling internal transport
barriers (ITBs). These internal features are termed ITB-like shapes
throughout this subsection. This construction samples a range of
profile shapes while retaining positive, monotonically decreasing
density and temperature profiles and a zero radial derivative at
the magnetic axis\cite{Lee2026}. These are deliberately prescribed synthetic
profiles designed to cover a controlled range of inputs to spectral
synthesis. They are not obtained by solving plasma transport or
power-balance equations; the chosen shapes and sampling ranges
are assumptions of the synthetic library. In particular, an
ITB-like shape denotes a prescribed local steepening of a profile,
not a physically established transport barrier. The generator
does not calculate transport suppression or the formation dynamics
of an ITB. Its feature locations, widths, amplitudes, and sampling
probabilities characterize synthetic shapes rather than measured
barrier properties or their occurrence rates in a plasma.

\subsubsection{Density and temperature profiles}
For $f\in\{n_e,T_e,T_i\}$, the profile is constructed through its
normalized logarithmic gradient,
\begin{equation}
G_f(\rho)
=
-\frac{\mathrm{d}\ln f}{\mathrm{d}\rho}.
\label{eq:synthetic_log_gradient}
\end{equation}
The gradient-based construction is chosen to generate the desired
shape constraints directly\cite{Fischer2020}. For $f>0$, the identity
$f'(\rho)=-G_f(\rho)f(\rho)$ shows that a nonnegative $G_f$
produces an outward non-increasing profile. The construction sets 
$G_f$ proportional to $\rho H_f$, with $H_f>0$: the factor
$\rho$ makes the gradient vanish at the magnetic axis, while
$G_f>0$ for $\rho>0$ allows the profile to decrease immediately
away from the axis. This enforces a zero derivative at the axis
without prescribing a flat profile over a finite core region.
The spatial distribution of the decrease is controlled by a positive
auxiliary function,
\begin{align}
H_f(\rho)
&=
\overline{H}_f(\rho)
\exp\!\left[\sigma_f\widetilde{z}_f(\rho)\right],
\label{eq:synthetic_positive_field}\\
\overline{H}_f(\rho)
&=
A_f+B_f\rho^{p_f}
+A_{\mathrm{ped},f}
\operatorname{sech}^{2}
\!\left(\frac{\rho-\rho_{\mathrm{ped}}}{w_{\mathrm{ped}}}\right)
\nonumber\\
&\quad+
b_f A_{\mathrm{ITB},f}
\operatorname{sech}^{2}
\!\left(\frac{\rho-\rho_{\mathrm{ITB},f}}
{w_{\mathrm{ITB},f}}\right),
\label{eq:synthetic_mean_gradient}
\end{align}
where $b_f\in\{0,1\}$ indicates whether an ITB-like shape is included\cite{Ida2008}.
The background term $A_f+B_f\rho^{p_f}$ controls the gradual radial
variation, while the two $\operatorname{sech}^{2}$ terms concentrate
the decrease near the prescribed pedestal and ITB-like shape locations. Their
amplitudes specify relative enhancements of the auxiliary field,
rather than increments in temperature or density.

Smooth random variations are introduced through $\widetilde z_f$.
On the radial grid, the underlying Gaussian vector is sampled as
\begin{equation}
\boldsymbol z_f=\mathbf L_f\boldsymbol\xi_f,
\qquad
\boldsymbol\xi_f\sim\mathcal N(\boldsymbol0,\mathbf I),
\qquad
\mathbf L_f\mathbf L_f^{\mathsf T}
=\mathbf K_f+\eta\mathbf I,
\label{eq:synthetic_random_field}
\end{equation}
where $\mathbf K_f$ is the unit-variance covariance matrix of a
zero-mean Gaussian process evaluated at the radial nodes,
$\mathbf L_f$ is its regularized Cholesky factor, and $\eta>0$ is
a small diagonal regularization. The values used in
Eq.~\eqref{eq:synthetic_positive_field} are
\begin{equation}
\widetilde z_f(\rho_j)
=\max\!\left[-3,\min\!\left(3,z_{f,j}\right)\right].
\label{eq:synthetic_random_field_clip}
\end{equation}
The covariance makes neighboring radial values vary coherently.
Its correlation length changes smoothly between the core,
intermediate, and outer values
$(\ell_{\mathrm{core},f},\ell_{\mathrm{mid},f},
\ell_{\mathrm{outer},f})$ listed in
Table~\ref{tab:synthetic_profile_parameters}.
For a profile with an ITB-like shape, a shorter intermediate correlation
length allows more localized random variations around the barrier.
Without an ITB-like shape, the intermediate length is sampled between 0.9 and
1.1 times the core value. A positive lower bound is applied to
the correlation length.

The factor $\exp[\sigma_f\widetilde z_f(\rho)]$ introduces
multiplicative variations around $\overline H_f$ while keeping
$H_f$ positive. The parameter $\sigma_f$ controls their strength;
setting $\sigma_f=0$ recovers the unperturbed shape
$H_f=\overline H_f$. These random draws increase the diversity of
the synthetic profiles and are not conditioned on experimental
observations.

The factor $\rho$ imposes the axis-gradient condition, while an
overall normalization fixes the total logarithmic decrease between
the prescribed endpoints:
\begin{equation}
G_f(\rho)
=
\frac{\ln(f_0/f_{\mathrm{edge}})}
{\displaystyle\int_0^1 sH_f(s)\,\mathrm{d}s}
\,\rho H_f(\rho),
\label{eq:synthetic_gradient_normalization}
\end{equation}
and the profile follows from
\begin{equation}
f(\rho)
=
f_0
\exp\!\left[
-\int_0^\rho G_f(s)\,\mathrm{d}s
\right].
\label{eq:synthetic_profile_integral}
\end{equation}
Here $f_0$ and $f_{\mathrm{edge}}$ are the prescribed axis and
edge values. This construction satisfies
$f(0)=f_0$ and $f(1)=f_{\mathrm{edge}}$.
The exponential reconstruction preserves positivity, and
$f_0>f_{\mathrm{edge}}$ gives the positive normalization required
for outward decrease. Thus, the endpoint normalization sets the
total logarithmic drop, while the positive auxiliary field and
the factor $\rho$ impose monotonicity and the axis-gradient
condition, respectively.
The integrals are evaluated using cumulative trapezoidal
integration on the radial grid.

Table~\ref{tab:synthetic_profile_parameters} lists the principal
sampling ranges. Parameters specified by intervals are sampled
uniformly unless a conditional rule is stated below. The pedestal
location and width are shared by the density and temperature
profiles within each realization.

\begin{table}[!htb]
\centering
\caption{Sampling ranges for the synthetic density and temperature
profiles. Central and edge density values are in
$10^{19}\,\mathrm{m}^{-3}$, and temperatures are in keV.
The remaining parameters are dimensionless because $\rho$ is
dimensionless. Intermediate correlation-length ranges refer to
profiles with an ITB-like shape.}
\label{tab:synthetic_profile_parameters}
\small
\setlength{\tabcolsep}{5pt}
\renewcommand{\arraystretch}{1.12}
\begin{tabular}{lccc}
\toprule
Parameter & $n_e$ & $T_e$ & $T_i$\\
\midrule
Central value $f_0$
& $[2.5,5.0]$ & $[1.0,10.0]$ & $[0.8,10.0]$\\
Edge value $f_{\mathrm{edge}}$
& $[0.10,1.00]$ & $[0.05,0.20]$ & $[0.05,0.20]$\\
Baseline coefficient $A_f$
& $[0.70,1.30]$ & $[0.65,1.25]$ & $[0.65,1.25]$\\
Baseline coefficient $B_f$
& $[0.20,0.90]$ & $[0.35,1.20]$ & $[0.35,1.25]$\\
Baseline exponent $p_f$
& $[1.0,3.0]$ & $[0.8,2.5]$ & $[0.8,2.5]$\\
Pedestal amplitude $A_{\mathrm{ped},f}$
& $[1.2,3.5]$ & $[1.8,5.0]$ & $[1.5,4.5]$\\
ITB-like shape amplitude $A_{\mathrm{ITB},f}$
& $[0.8,2.5]$ & $[1.5,5.0]$ & $[2.5,7.0]$\\
Perturbation amplitude $\sigma_f$
& $[0.05,0.14]$ & $[0.05,0.16]$ & $[0.06,0.18]$\\
Core length $\ell_{\mathrm{core},f}$
& $[0.20,0.36]$ & $[0.16,0.30]$ & $[0.15,0.30]$\\
Intermediate length $\ell_{\mathrm{mid},f}$
& $[0.045,0.10]$ & $[0.025,0.075]$ & $[0.020,0.070]$\\
Outer length $\ell_{\mathrm{outer},f}$
& $[0.12,0.26]$ & $[0.09,0.22]$ & $[0.08,0.20]$\\
Minimum correlation length
& $0.010$ & $0.008$ & $0.008$\\
\midrule
Pedestal location $\rho_{\mathrm{ped}}$
& \multicolumn{3}{c}{$[0.86,0.96]$}\\
Pedestal width $w_{\mathrm{ped}}$
& \multicolumn{3}{c}{$[0.025,0.060]$}\\
ITB-like shape location $\rho_{\mathrm{ITB},f}$
& \multicolumn{3}{c}{$[0.25,0.65]$}\\
ITB-like shape width $w_{\mathrm{ITB},f}$
& \multicolumn{3}{c}{$[0.030,0.090]$}\\
\bottomrule
\end{tabular}
\end{table}

An ion-temperature ITB-shape is proposed with probability 0.35.
Conditional on its presence, electron-temperature and density
ITBs are proposed with probabilities 0.60 and 0.30, respectively.
Their probabilities in the absence of an ion-temperature ITB-like shape are
0.08 and 0.04. When an ion-temperature ITB-like shape is present, the proposed
electron-temperature and density ITB-like shape locations are distributed
around its location with Gaussian standard deviations of 0.035
and 0.045 in $\rho$, respectively, and are restricted to the
allowed interval. These probabilities define the sampling
procedure; the accepted frequencies can differ after quality
control.

\subsubsection{Rotation profiles and sample acceptance}

Rotation profiles are constructed by integrating a signed gradient
with the same axis-symmetry structure:
\begin{equation}
V_t(\rho)
=
V_{t0}
+
\left(V_{t,\mathrm{edge}}-V_{t0}\right)
\frac{\displaystyle\int_0^\rho sH_v(s)\,\mathrm{d}s}
{\displaystyle\int_0^1 sH_v(s)\,\mathrm{d}s},
\label{eq:synthetic_rotation_profile}
\end{equation}
where $H_v$ is positive and contains a smooth baseline, an optional
localized shear enhancement, and a nonstationary Gaussian-process
perturbation. Equation~\eqref{eq:synthetic_rotation_profile}
connects the prescribed axis and edge velocities and gives
$V_t'(0)=0$. For unequal endpoints, its gradient retains the sign
of $V_{t,\mathrm{edge}}-V_{t0}$.

The axis velocity is sampled conditionally on the central ion
temperature, while the edge velocity is sampled from
$[-15,15]\,\mathrm{km\,s^{-1}}$.
Table~\ref{tab:synthetic_rotation_parameters} summarizes the
rotation settings. When an ion-temperature ITB-like shape is present,
the rotation-shear location is sampled around its location with
a standard deviation of 0.04 in $\rho$ and restricted to the
allowed shear interval. The shear width is obtained by multiplying
the ion-temperature ITB-like shape width by a uniformly sampled factor
between 0.8 and 1.3, followed by restriction to the specified
width interval.

\begin{table}[!htb]
\centering
\caption{Sampling settings for synthetic rotation profiles.
Velocities are in $\mathrm{km\,s^{-1}}$. Probabilities refer to
the proposed shear state before sample acceptance.}
\label{tab:synthetic_rotation_parameters}
\small
\renewcommand{\arraystretch}{1.12}
\begin{tabular}{lc}
\toprule
Parameter or condition & Sampling range or probability\\
\midrule
$V_{t0}$ for $T_i(0)<2\,\mathrm{keV}$
& $[-20,20]$\\
$V_{t0}$ for $2\leq T_i(0)\leq4\,\mathrm{keV}$
& $[40,100]$\\
$V_{t0}$ for $T_i(0)>4\,\mathrm{keV}$
& $[60,200]$\\
Edge velocity $V_{t,\mathrm{edge}}$
& $[-15,15]$\\
Shear probability with an ion-temperature ITB-like shape
& $0.70$\\
Shear probability without an ion-temperature ITB-like shape
& $0.12$\\
Shear location $\rho_{\mathrm{shear}}$
& $[0.20,0.70]$\\
Shear width $w_{\mathrm{shear}}$
& $[0.030,0.110]$\\
Baseline coefficient $A_v$
& $[0.8,1.3]$\\
Baseline coefficient $B_v$
& $[0.1,0.7]$\\
Baseline exponent $p_v$
& $[0.8,2.5]$\\
Shear-enhancement amplitude
& $[0.8,3.0]$\\
Perturbation amplitude $\sigma_v$
& $[0.04,0.14]$\\
Core correlation length
& $[0.16,0.34]$\\
Intermediate length with a shear feature
& $[0.030,0.10]$\\
Outer correlation length
& $[0.10,0.24]$\\
\bottomrule
\end{tabular}
\end{table}

Each generated realization is checked for finite values,
positive density and temperatures, outward monotonicity of
$n_e$, $T_e$, and $T_i$, and the imposed axis-gradient conditions.
A requested ITB-like shape is additionally required to produce a sufficiently
prominent local enhancement of the logarithmic gradient.
Its prominence is measured as the maximum gradient within the
barrier region divided by the median gradient in the neighboring
shoulders. The acceptance thresholds are 1.15, 1.25, and 1.35
for density, electron temperature, and ion temperature,
respectively. Realizations that fail these checks are regenerated.

The accepted profiles are supplied to the emission and
instrument-response calculations to obtain paired plasma-state
and detector-spectrum realizations. The parameter ranges,
conditional feature probabilities, and acceptance criteria
define the synthetic sampling distribution. The imposed
monotonicity and barrier structures describe this selected profile
family and do not establish that it represents all experimentally
accessible plasma states. When validated transport, power-balance,
or integrated plasma-model calculations are available for the
conditions of interest, their predicted profiles should be used
preferentially to construct the synthetic library, so that its
inputs are more closely tied to the underlying physical models.
The present prescribed construction can supplement such results
by providing controlled variations in profile shape.
The use of these
realizations for neural-network training, including data
partitioning and spectral augmentation, is described in Section~\ref{sec:cnn}.

\subsection{Local argon emission and spectral integration}

The local argon spectrum is constructed around the helium-like argon
resonance $w$-line  at approximately $3.9494\,\mathrm{\AA}$, together
with the satellite lines included in the adopted emission model.
At each sampled position, the equilibrium mapping determines the
radial coordinate $\rho$, from which the local plasma parameters
and impurity profiles are obtained. The line emissivity is
synthesized as
\begin{equation}
\varepsilon(\rho,\lambda)
=
\sum_{\ell}
A_{\ell}(\rho)\,
V_{\ell}\!\left[
\lambda-\lambda_{\ell}-\Delta\lambda_{\ell}(\rho);
\sigma_{\lambda,\ell}(\rho),\gamma_{\ell}
\right],
\label{eq:local_argon_spectrum}
\end{equation}
where $\lambda_{\ell}$ is the rest wavelength of transition $\ell$,
and $A_{\ell}(\rho)$ is its local emissivity.
The $w$-line amplitudes are evaluated using the impurity profiles
obtained from STRAHL.The local electron temperature determines the relative satellite-line amplitudes in the adopted emission model\cite{Motoshi2010,Shi2010}.It should be emphasized here that the transport coefficients significantly affect the intensity distribution profiles, which are discussed in Section \ref{sec:cnn}. In this work, $D=0.1\ \mathrm{m^2/s}$ and $v=0\ \mathrm{m/s}$ are adopted unless otherwise stated.

Each $V_{\ell}$ is a Voigt profile normalized to unit area,
combining a Gaussian thermal contribution with a Lorentzian
component whose half-width at half-maximum is $\gamma_{\ell}$ associated with natural broadening.
For the Gaussian contribution, assuming a Maxwellian ion velocity distribution, the Gaussian
standard deviation and Doppler shift are
\begin{equation}
\sigma_{\lambda,\ell}
=
\lambda_{\ell}
\sqrt{\frac{k_{\mathrm{B}}T_i}{m_{\mathrm{Ar}}c^2}},
\qquad
\Delta\lambda_{\ell}
=
\lambda_{\ell}\frac{v_{\mathrm{LOS}}}{c},
\label{eq:argon_doppler}
\end{equation}
where $m_{\mathrm{Ar}}$ is the argon ion mass and $v_{\mathrm{LOS}}$
is the local velocity projected onto the viewing direction,
taken as positive for a redshift. Here, $T_i$ is expressed in
temperature units, so that $k_{\mathrm{B}}T_i$ is the thermal
energy. The local bremsstrahlung emissivity $b(\rho,\lambda)$
is calculated separately and added to the synthesized line
spectrum.

The resulting local spectra are accumulated along each viewing
line through the plasma. Before applying the instrumental
response, the line-integrated spectrum can be written as
\begin{equation}
I_c(\lambda)
\simeq
\sum_j
\left[
\varepsilon(\rho_{cj},\lambda)
+
b(\rho_{cj},\lambda)
\right]
\Delta s_{cj},
\label{eq:argon_los_discrete}
\end{equation}
where $\rho_{cj}$ and $\Delta s_{cj}$ denote the radial coordinate
and path length of segment $j$ along viewing line $c$,
respectively. The accumulated spectrum therefore combines
emission from regions with different temperatures, impurity
densities, and projected velocities.

\subsection{Validation of the forward model}
\label{sec:forward_model_validation}
To validate the accuracy of the forward model, the synthetic results are assessed at the levels of
LOS weighting and detector-spectrum synthesis. First, in the
absence of rotation, the line-integrated ion temperature calculated from
local emission-contribution weights is compared with that obtained by
conventional spectral fitting to examine the reliability of the
LOS weighting. Second, the synthesized detector spectra are
evaluated using a previously trained neural network based on experimental data to assess the combined
effects of spectral emission, spatial integration, and the instrumental
response on the inferred temperature.

\subsubsection{Line-integrated temperature consistency in the absence of rotation}
\label{sec:forward_weighted_lineti}

The synthetic test sets the toroidal velocity to zero throughout the emitting region to remove rotational broadening.

For each LOS,
a reference line-integrated ion temperature is calculated directly from
the local temperatures and emission contributions by matching the
half-maximum width of their superposed thermal Gaussian components.
This reference is compared with the temperature obtained by conventional
Voigt fitting of the corresponding synthetic detector spectrum.

\begin{figure}[!htb]
\centering
\includegraphics[width=\linewidth]{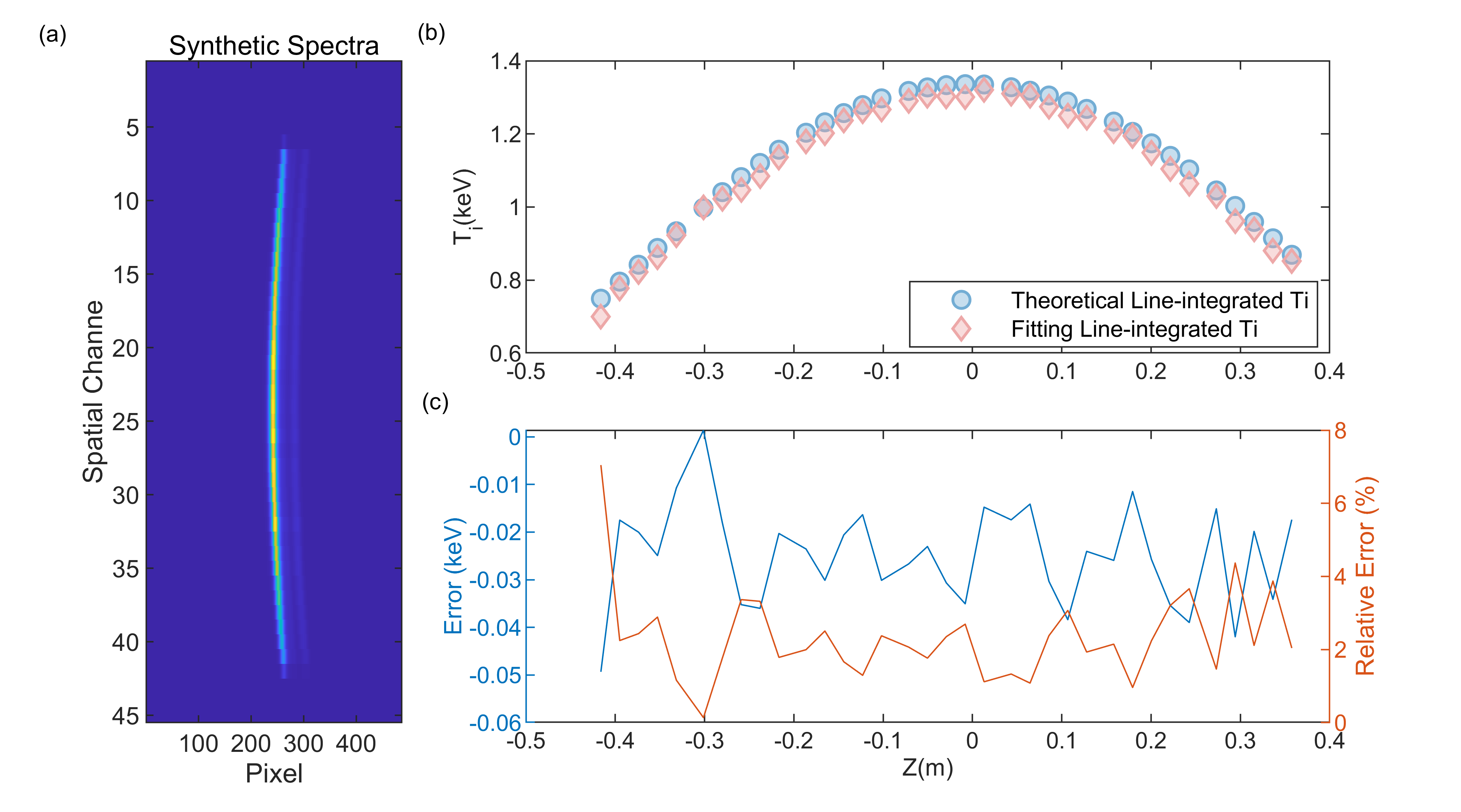}
\caption{Validation with zero rotation. (a) The synthetic detector spectrum.
(b) Line-integrated ion temperatures calculated from the local
emission contributions (blue circles) and obtained by Voigt fitting
(pink diamonds). (c) Error
(blue, left axis) and its value divided by the calculated
temperature (orange, right axis).}
\label{fig:zero_rotation_lineti}
\end{figure}

As shown in Fig.~\ref{fig:zero_rotation_lineti}(b), the two estimates follow
the same spatial variation across 35 channels, reaching approximately
$1.3\,\mathrm{keV}$ near $Z=0$. The fitted values are slightly lower overall,
with a root-mean-square difference of $26.94\,\mathrm{eV}$ and a mean
relative absolute difference of $2.27\%$, evaluated against the calculated
reference. This agreement supports the consistency of the LOS
contribution calculation with the temperature recovered from the
synthesized spectra in this zero-rotation case.

\subsubsection{Consistency with a previously trained ion-temperature network}
\label{sec:forward_network_consistency}

To assess the temperature-related spectral features of the synthetic data,
A pretrained CNN~\cite{lin2024prediction} predicts LineTi from the synthetic spectra with its parameters fixed. Voigt fits to the same spectra provide the LineTi reference values. The predicted line-integrated ion
temperatures were compared with reference values obtained by Voigt fitting of
the corresponding synthetic spectra. The network was neither retrained nor
calibrated using these reference values. The comparison tests whether the
generated spectra yield temperature estimates consistent with the established
spectral diagnostic.

\begin{figure}[!htb]
\centering
\includegraphics[width=8cm]{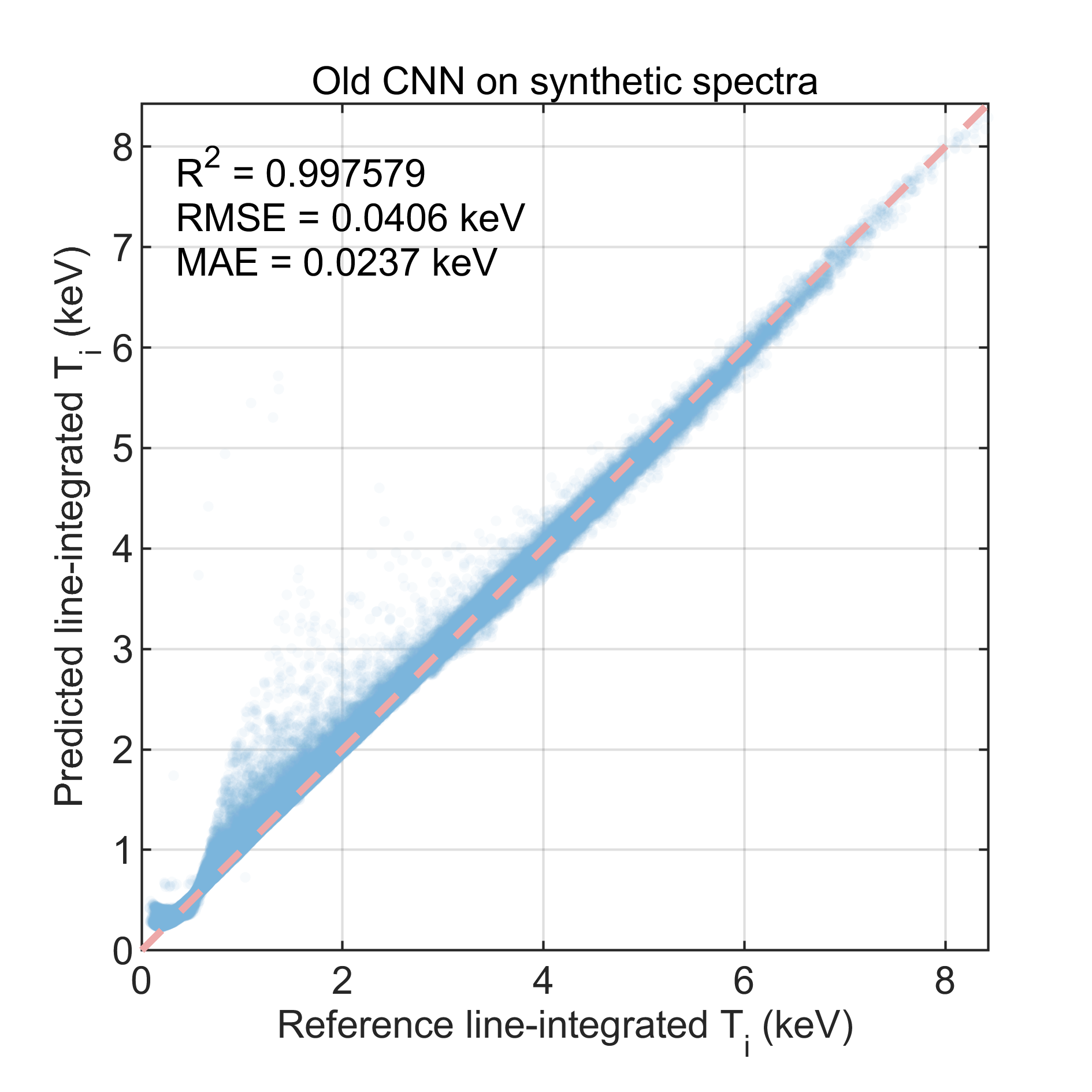}
\caption{Comparison between line-integrated ion temperatures predicted by the
previously trained network and reference values obtained by Voigt fitting of
the synthetic spectra. The comparison includes 1,287,034 finite
realization--channel pairs from 35,001 synthetic realizations.
The dashed line denotes equality. The network parameters remain fixed
throughout the evaluation.}
\label{fig:network_lineti_consistency}
\end{figure}

The comparison includes 1,287,034 finite
channel-level reference values from 35,001 synthetic realizations.
Figure~\ref{fig:network_lineti_consistency} compares the network predictions
with the fitted reference temperatures. The coefficient of determination,
root-mean-square error, and mean absolute error are defined as
\begin{align}
R^2 &= 1 -
\frac{\sum_{n=1}^{N}(\widehat{T}_{i,n}^{\mathrm{line}}
      -T_{i,n}^{\mathrm{ref}})^2}
{\sum_{n=1}^{N}(T_{i,n}^{\mathrm{ref}}
      -\overline{T}_{i}^{\mathrm{ref}})^2},
\label{eq:network_lineti_r2}\\
\mathrm{RMSE} &= \left[
\frac{1}{N}\sum_{n=1}^{N}(\widehat{T}_{i,n}^{\mathrm{line}}
      -T_{i,n}^{\mathrm{ref}})^2\right]^{1/2},\\
\mathrm{MAE} &= \frac{1}{N}\sum_{n=1}^{N}
\left|\widehat{T}_{i,n}^{\mathrm{line}}-T_{i,n}^{\mathrm{ref}}\right|.
\end{align}
Here $n$ indexes a valid realization--channel pair, and
$\overline{T}_{i}^{\mathrm{ref}}$ is the mean reference temperature over
these pairs. The network achieves $R^2=0.997579$,
$\mathrm{RMSE}=40.6\,\mathrm{eV}$, and
$\mathrm{MAE}=23.7\,\mathrm{eV}$.

These results support the consistency of the temperature-dependent features
in the generated spectra and the retained predictive performance of the
previously trained network on this synthetic dataset. The reference
temperatures are effective quantities obtained from line-integrated spectra rather
than local temperature measurements. The assessment uses the original
synthetic spectra without additional noise injection.

The developed forward model establishes a direct relationship between local plasma profiles and the detector signals measured by EAST TXCS, accounting for the spatial integration of plasma emission and the instrumental response. Based on this model, two complementary approaches are developed for spectroscopic parameter inference. First, a Bayesian inference framework is employed to reconstruct local plasma parameters from line-integrated spectra while quantifying the associated uncertainties. Second, synthetic spectra generated by the forward model are used to train neural networks for local parameter inference. These two approaches are presented in the following sections.

\section{Bayesian inversion and acceleration with a forward surrogate}
\label{sec:3}
\subsection{The inversion problem in X ray crystal spectroscopy}
Recovering local plasma parameters from line-integrated measurements remains a central challenge in XCS. As each measured spectrum contains emission from different positions along the LOS, the observed line intensity, centroid, and width are jointly determined by the local emissivity, ion temperature, and projected flow velocity. Consequently, parameters obtained by directly fitting the measured spectra do not necessarily represent their local values. An inversion is therefore required to reconstruct the radial profiles needed for plasma transport studies and performance assessment.

A geometry-based Abel inversion method has previously been developed for EAST\cite{lin2023inversion}. In this approach, the plasma cross-section is divided into emitting zones according to the magnetic equilibrium reconstructed by EFIT. A path-length matrix (L) is then constructed to describe the contribution of each zone to the corresponding LoS. Assuming that the local parameters can be represented within each zone, the local distribution can be reconstructed from the measured signals using this matrix. 

Although this method provides an established approach for local profile reconstruction, several limitations remain. First, the inversion can amplify errors in the measured signals and geometric matrix, particularly in the core region, where contributions from overlapping emitting zones must be separated. Moreover, the conventional Abel reconstruction provides a single estimate of the radial profile under the adopted assumptions and inversion procedure, without directly characterizing the range of profiles consistent with the measurements or their associated uncertainties. These limitations motivate the use of a Bayesian framework, in which local plasma profiles can be inferred together with their posterior uncertainties.
\subsection{The Bayesian framework} 

The Bayesian framework is employed to infer local ion-temperature and toroidal-velocity profiles by comparing measured spectra with predictions from the forward model described above\cite{Chilenski2018}. Both profiles are represented on 101 radial nodes ($\rho=0$--$1$) and assigned Gaussian-process (GP) priors, with mean profiles initialized from mapped line-integrated estimates. A non-stationary Gibbs kernel is adopted to allow the radial correlation length to vary between the plasma core and edge, providing flexibility in representing different profile shapes.

The radial correlation length is defined as
\begin{equation}
\ell(\rho)
=
\frac{\ell_c+\ell_e}{2}
-
\frac{\ell_c-\ell_e}{2}
\tanh\left(\frac{\rho-\rho_0}{w}\right),
\label{eq:correlation_length}
\end{equation}
where $\ell_c$ and $\ell_e$ characterize the core and edge correlation lengths, respectively, while $\rho_0$ and $w$ determine the transition position and width. The corresponding covariance matrix is
\begin{equation}
K^{(f)}_{ij}
=
s_f^2
\sqrt{
\frac{2\ell_i\ell_j}
{\ell_i^2+\ell_j^2}
}\,
\exp\!\left[
-\frac{(\rho_i-\rho_j)^2}
{\ell_i^2+\ell_j^2}
\right]
+\eta f_{\mathrm{ref}}^2\delta_{ij}.
\label{eq:gibbs_covariance}
\end{equation}
Here $\ell_i=\ell(\rho_i)$, and $s_f=c\,f_{\mathrm{ref}}$ sets the
amplitude of prior fluctuations about the reference profile.
The factor $c$ is dimensionless, and the positive scale
$f_{\mathrm{ref}}$ is fixed before sampling. By default, it is the
maximum reference ion temperature for $T_i$ and the maximum absolute
reference velocity for $V_t$. If the reference velocity vanishes
everywhere and $V_t$ is sampled, a positive velocity scale is supplied
explicitly. The $\eta=10^{-8}$ improves the stability
of the Cholesky factorization.
The sampler uses the full covariance matrix. In joint reconstruction,
each profile has its own hyperparameter vector $(c,\ell_c,\ell_e,\rho_0,w)$,
which is updated in a separate block. The Gamma and Beta hyperpriors
are listed in Table~\ref{tab:gp_hyperpriors}. The sampler restricts
$T_i$ to positive values and allows $V_t$ to take either sign.

\begin{table}[!htb]
\centering
\caption{Hyperparameter definitions and prior distributions
for the non-stationary Gaussian-process model.}
\label{tab:gp_hyperpriors}
\begin{tabular}{llll}
\toprule
Parameter & Description & Hyperprior & Mean \\
\midrule
$c$ &
Amplitude factor &
$\mathrm{Gamma}(4,\,0.10)$ &
$0.400$ \\

$\ell_c$ &
Core correlation length &
$\mathrm{Gamma}(4,\,0.25/3)$ &
$0.333$ \\

$\ell_e$ &
Edge correlation length &
$\mathrm{Gamma}(4,\,0.10/3)$ &
$0.133$ \\

$\rho_0$ &
Transition position &
$\mathrm{Beta}(4,\,2)$ &
$0.667$ \\

$w$ &
Transition width &
$\mathrm{Gamma}(4,\,0.08/3)$ &
$0.107$ \\
\bottomrule
\end{tabular}

\smallskip
\begin{minipage}{0.95\linewidth}
\footnotesize
The Gamma distribution is parameterized by shape
and scale, while the Beta distribution is
parameterized by its two shape parameters.
Independent sets of hyperparameters are assigned
to the ion-temperature and toroidal-velocity profiles.
\end{minipage}
\end{table}

The likelihood is constructed by comparing the measured and predicted spectra after identical peak alignment, normalization, and spectral-window selection. Each spectrum is extracted over 101 pixels, extending from $-40$ to $+60$ pixels relative to its peak, normalized by its maximum, and subsequently restricted to 41 pixels for fitting. Assuming independent Gaussian residuals, the log-likelihood is expressed as
\begin{equation}
\log\mathcal{L}
=
-\frac{1}{2}
\sum_{c,p}
\left[
\frac{
\left(F_{cp}-y_{cp}\right)^2
}{
\sigma_{cp}^2
}
+
\log\sigma_{cp}^2
\right]
+\mathrm{const.},
\label{eq:spectral_likelihood}
\end{equation}
where $F_{cp}$ and $y_{cp}$ represent the predicted and measured normalized spectra, respectively. The initial residual standard deviation is set to 0.5, with no additional surrogate-model uncertainty included. This preprocessing emphasizes spectral-shape information rather than relative intensities or absolute peak positions.

Posterior sampling is performed using a Markov chain Monte Carlo (MCMC) scheme. The temperature and velocity profiles are updated using the preconditioned Crank--Nicolson (pCN) algorithm, while the GP hyperparameters are updated using Metropolis--Hastings steps\cite{Cotter2013}. A neural-network surrogate of the forward model is employed to accelerate spectral evaluations during sampling. The starting run consists of 3000 iterations, including 1000 burn-in iterations, and every fifth subsequent sample is retained, yielding 400 posterior samples. The reconstructed profiles are summarized by their posterior means and pointwise 5th--95th percentile intervals.

\subsection{Validation using synthetic data}
\label{sec:bayesian_synthetic_validation}

The reconstruction capability of the proposed Bayesian inversion method is examined using fully synthetic data. Synthetic line-integrated spectra are generated from prescribed plasma profiles with a known local ion-temperature distribution. The toroidal-velocity profile is set to $V_t(\rho)=0$ throughout the plasma and held fixed during temperature reconstruction. Bayesian and conventional Abel inversion are applied to the same synthetic spectral inputs with consistent equilibrium and diagnostic information. The prescribed local target profile provides the ground truth for this controlled comparison. The Bayesian result is reported as a posterior mean profile with a pointwise 90\% credible interval.

\begin{figure}[!htb]
\centering
\includegraphics[width=8cm]{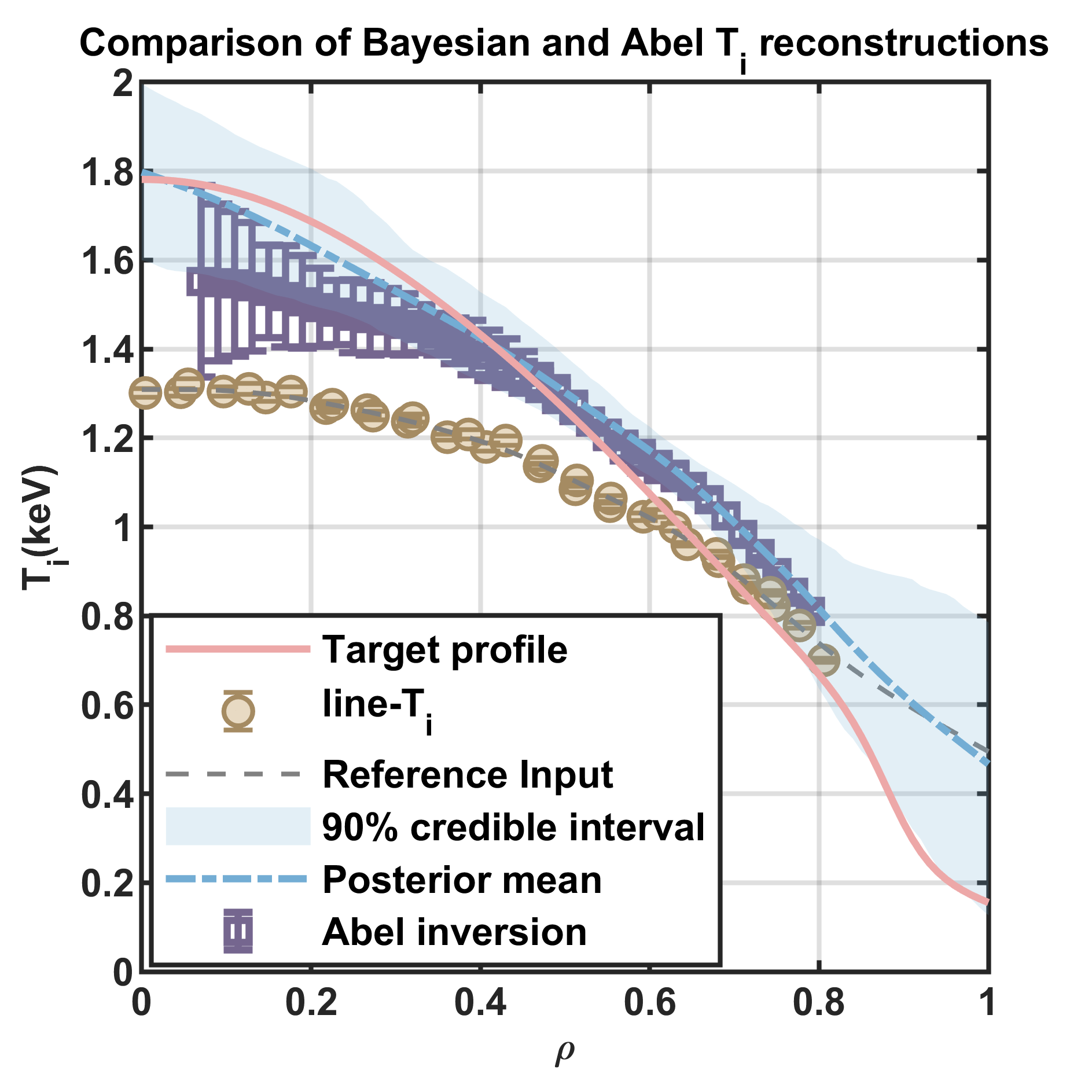}
\caption{Comparison of Bayesian and Abel ion-temperature reconstructions using synthetic data.}
\label{synthetic_validation}
\end{figure}

Figure~\ref{synthetic_validation} compares the reconstructed ion-temperature profiles with the prescribed target. The synthetic line-integrated temperature estimates and the curve labeled initial reference input are also shown. These input quantities are distinguished from the known local target profile used to assess reconstruction accuracy.

In the inner region, the Abel reconstruction lies below the target profile, whereas the Bayesian posterior mean follows the target more closely. This comparison indicates improved recovery of the core temperature by the Bayesian method in this synthetic case. At intermediate radii, the differences between the two reconstructions become smaller, and both methods reproduce the overall decreasing trend of the temperature profile.

Toward the plasma edge, the Bayesian posterior mean remains above the target profile and does not fully reproduce its steep decrease. The credible interval broadens in this region, although the target falls outside the interval over part of the outer profile. The synthetic test thus demonstrates improved core reconstruction for this prescribed case while also revealing residual discrepancies in the outer region. The uncertainty band describes pointwise posterior uncertainty; a single synthetic comparison does not establish its coverage over repeated realizations.

This controlled example assesses recovery of a known local temperature profile and the differences between the two inversion methods under the specified synthetic conditions.

\begin{figure}[!htb]
\centering
\includegraphics[width=\linewidth]{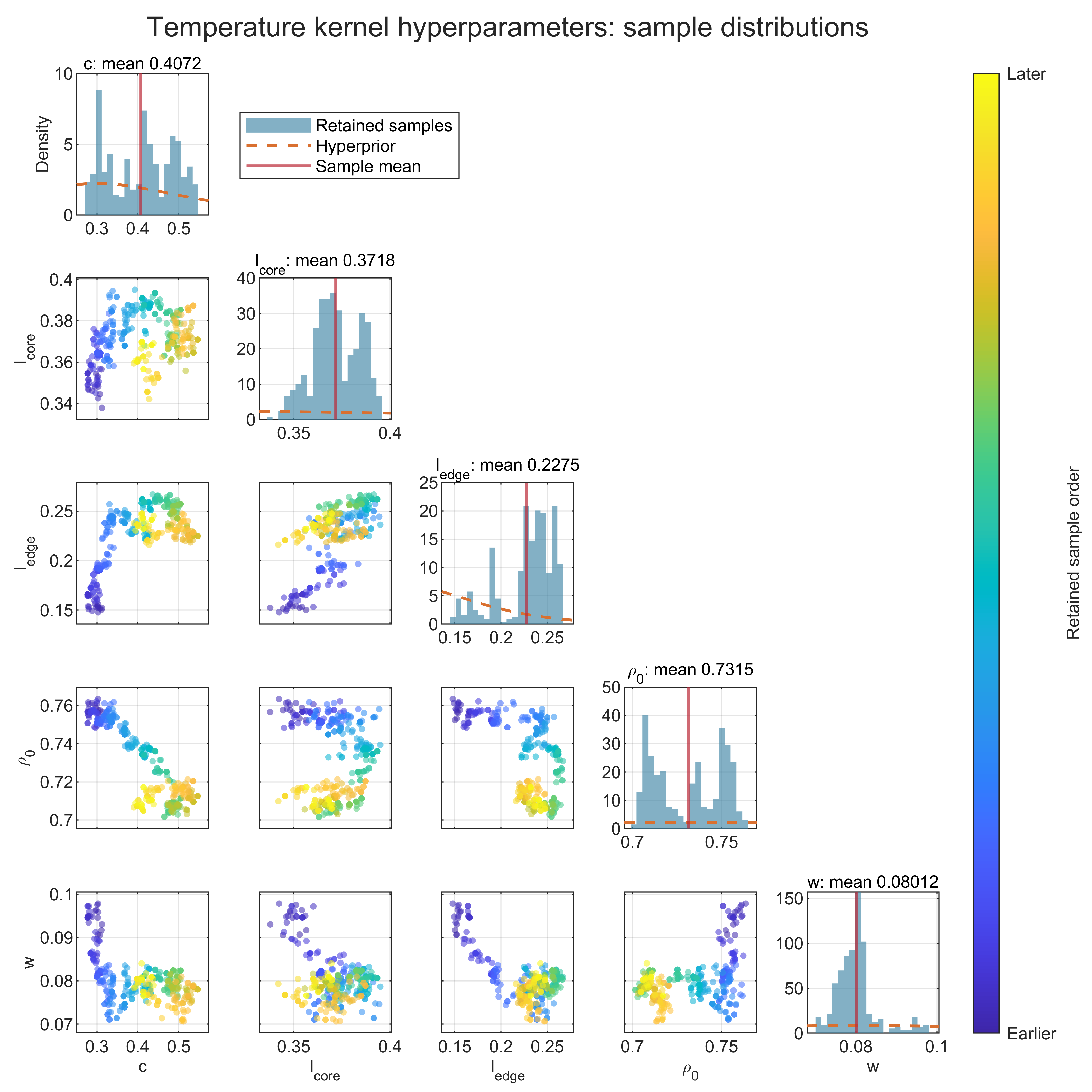}
\caption{Marginal and pairwise distributions of retained temperature-kernel
hyperparameter samples. Diagonal
panels show normalized histograms, sample means (solid red lines), and
original hyperprior densities (dashed orange lines). Lower-triangular
panels show paired samples colored by retained sampling order, progressing
from purple and blue for earlier samples to green and yellow for later
samples.}
\label{fig:temperature_hyper_joint}
\end{figure}

Figure~\ref{fig:temperature_hyper_joint} summarizes the retained samples
of the temperature-kernel hyperparameters.
The diagonal panels display marginal sample densities, sample means and
the original hyperprior factors. The lower-triangular panels show paired
samples colored by sampling order, from earlier samples in purple and blue
to later samples in green and yellow. The retained-sample means
are approximately
\begin{equation}
(\bar c,\bar\ell_c,\bar\ell_e,\bar\rho_0,\bar w)
=(0.4072,\,0.3718,\,0.2275,\,0.7315,\,0.08012).
\label{eq:temperature_hyper_sample_means}
\end{equation}
At these sample-mean values, the core correlation length exceeds the edge
correlation length, so the covariance model permits finer radial variation
toward the edge. The transition is located near $\rho=0.73$, with a width
parameter of approximately $0.08$. 

The paired distributions reveal dependence among several hyperparameters. The sampling-order colors remain separated in several panels, indicating different parameter regions.

\subsection{Neural-network surrogate for forward-model acceleration}
\label{sec:bayesian_forward_surrogate}

The synthetic comparison illustrates the ability of the forward-model-based
Bayesian framework to improve core-temperature reconstruction in the
prescribed case while providing spatially resolved uncertainty estimates.
However, each proposed profile update requires a new spectral prediction,
so repeated evaluations of the full physical forward model can make MCMC
sampling computationally demanding. To reduce this cost, a
neural-network surrogate is trained on spectra generated by the physical
model. The surrogate supplies spectral predictions within the existing
sampling procedure, while the profile priors and MCMC update rules retain
their definitions.

\begin{figure}[!htb]
\centering
\includegraphics[width=\linewidth]{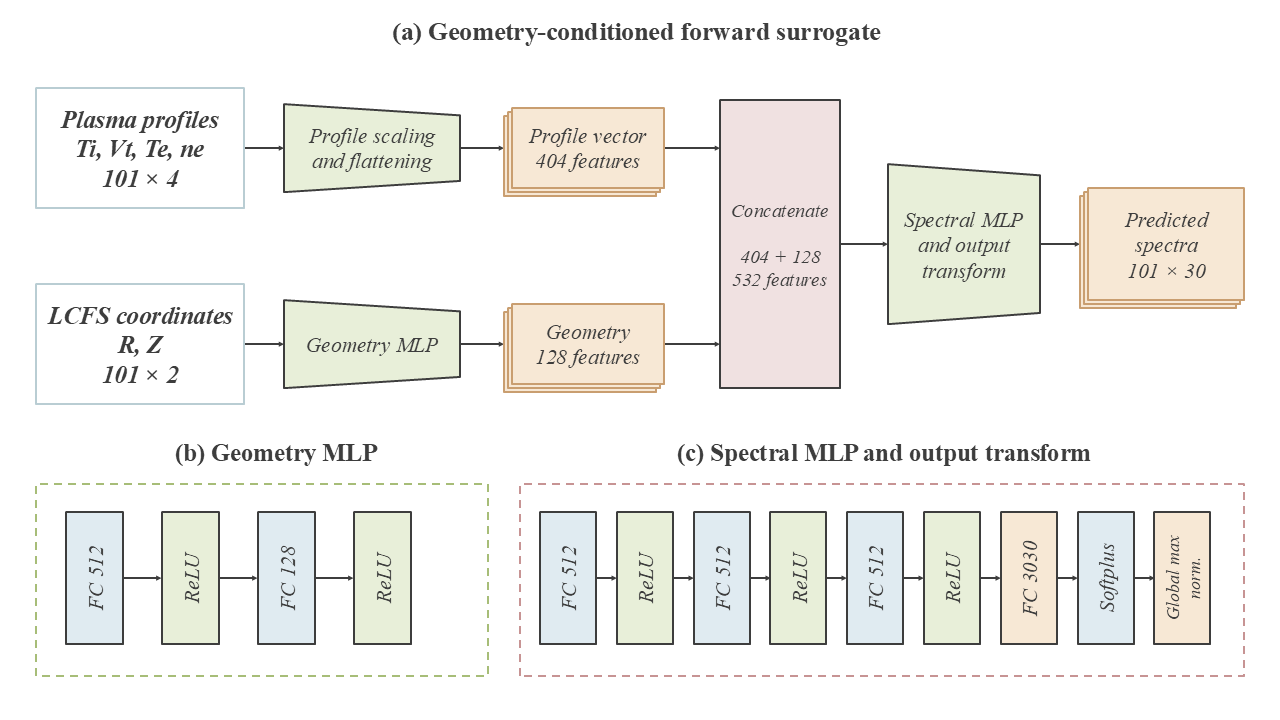}
\caption{ Architecture of the geometry-conditioned forward surrogate.}
\label{MLP}
\end{figure}

Figure ~\ref{MLP} shows the two inputs to the forward surrogate. The first is a 404-dimensional vector
formed by concatenating the 101-point profiles of $T_i$, $V_t/100$,
$T_e$ and $n_e/\max(n_e)$, where temperatures are expressed in keV and
the supplied velocity is in $\mathrm{km\,s^{-1}}$. The second represents
the LCFS by 101 boundary points, giving
202 coordinates after concatenating the $R$ and $Z$ components. A geometry
encoder maps these coordinates through fully connected layers of 512 and
128 units, each followed by a rectified linear unit (ReLU)~\cite{nair2010rectified}. Concatenating
the resulting geometry features with the profile input gives 532 features.
Three fully connected layers, each with 512 units and a ReLU activation,
then produce a shared representation. A final linear layer outputs
3030 values. A softplus transformation enforces nonnegative intensities,
and normalization by a single maximum over all output values yields a
$101\times30$ spectral array for raw diagnostic channels 11--40 ~\cite{dugas2000incorporating}. The
101 pixels represent peak-aligned relative spectral coordinates.

During surrogate-based inference, $T_e$, $n_e$ and the LCFS geometry are
fixed conditioning inputs, while the sampler updates $T_i$ and $V_t$.
The network weights are loaded once and held fixed throughout a sampling
run. Observed and predicted spectra use matched channel, pixel-window
and normalization conventions before entering the likelihood. Because
the surrogate approximates the processed physical-model response, its
use also approximates the likelihood. Spectral prediction errors,
agreement between the resulting posteriors and computational speedup
therefore require matched validation rather than an assumption of
identical inference results.

\begin{figure}[!htb]
\centering
\includegraphics[width=8cm]{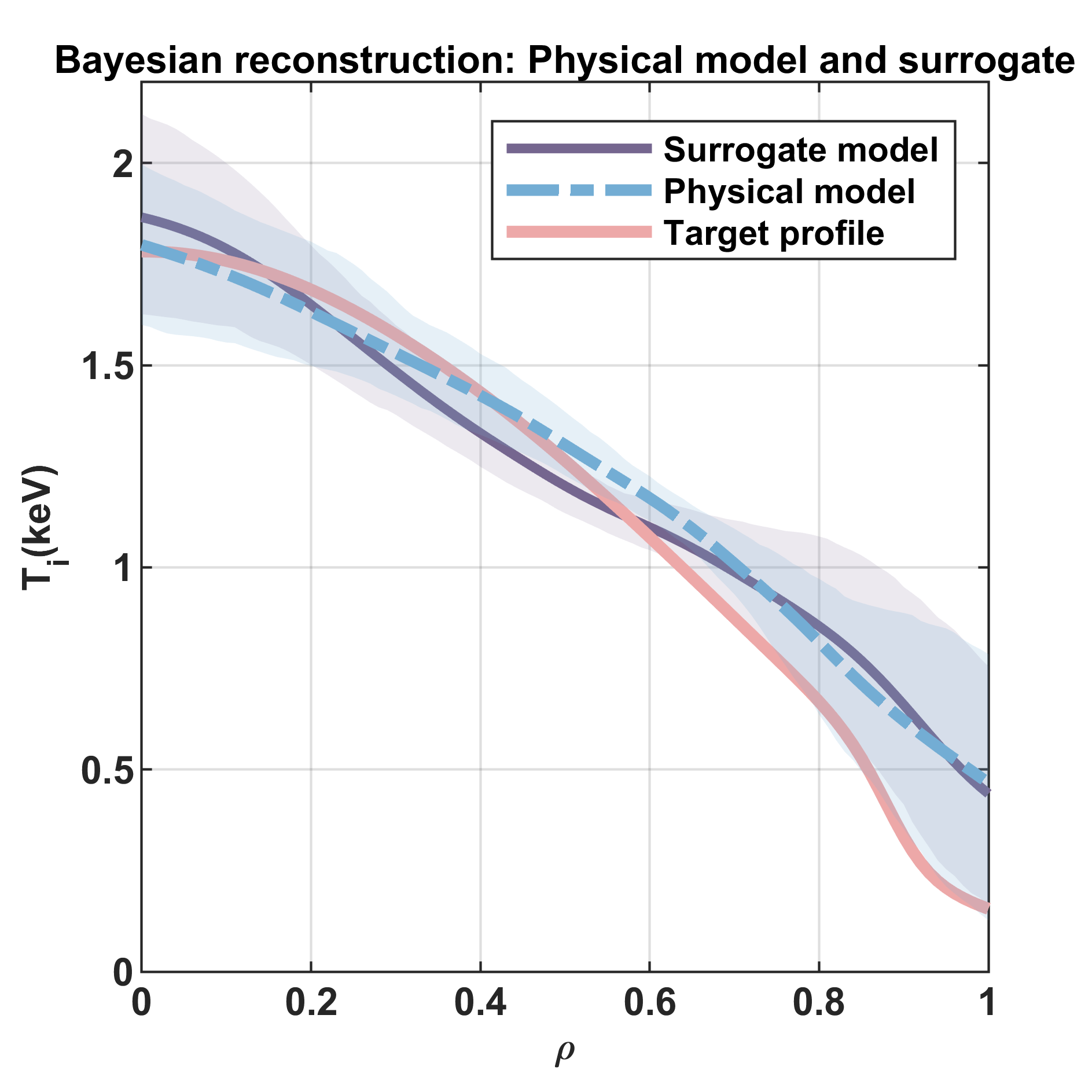}
\caption{Comparison of Bayesian ion-temperature reconstructions using the
full physical forward model and its neural-network surrogate for the same
synthetic case as Fig.~\ref{synthetic_validation}.}
\label{fig:full_model_surrogate_comparison}
\end{figure}

Figure~\ref{fig:full_model_surrogate_comparison} presents the Bayesian
reconstruction obtained with the surrogate for the same synthetic case
used in Fig.~\ref{synthetic_validation}. Both reconstructions use the
same synthetic spectral observations and prescribed target profile, with
$V_t(\rho)=0$ held fixed. Thus, the surrogate retains the velocity input
used during training, while the present comparison evaluates its
predictions at zero velocity.

The surrogate-based and physical-model posterior means show similar radial
trends, and their pointwise credible intervals overlap over much of the
profile. Differences remain in the inner and intermediate regions, while
the two mean profiles approach one another near the outer boundary. Both
reconstructions remain above the target over the outer region and do not
fully reproduce its steep decrease. The comparison therefore indicates
that the surrogate reproduces the main features of the full-model
temperature reconstruction in this non-rotating case, including the
remaining outer-profile discrepancy.For this zero-rotation comparison, the Bayesian reconstruction took
\(92{,}517.8\,\mathrm{s}\) with the full physical forward model and
\(2{,}930.5\,\mathrm{s}\) with the neural-network surrogate. The surrogate gives a \(31.6\) times speedup for the
complete reconstruction.

\section{Fast spectral inversion with a geometry-conditioned convolutional neural network}
\label{sec:cnn}

The Bayesian analysis in Section~\ref{sec:3} estimates radial profiles and their
uncertainty by sampling the posterior. The forward surrogate reduces
the cost of an individual spectral prediction, but the sampler still
evaluates the likelihood for successive profile proposals. A representative
surrogate-assisted reconstruction took approximately \(3{,}000\,\mathrm{s}\)
for one spectral observation. This cost motivates a direct inverse model
for processing many observations.

A geometry-conditioned convolutional neural network (CNN) is trained on
paired synthetic spectra and profiles. A single inference pass uses
the spectra and the LCFS to estimate local
ion temperature \(T_i\), electron temperature \(T_e\),  toroidal
velocity \(V_t\),and line-integrated temperature \(T_{i,\mathrm{line}}\) for
each of the 25 LOS. 

\subsection{Input representation and synthetic-data preparation}
\label{sec:cnn_data}

For each realization, the inverse model receives a spectral array
$\boldsymbol{X}\in\mathbb{R}^{81\times25}$ and an LCFS coordinate
vector $\boldsymbol{g}\in\mathbb{R}^{202}$. The rows of
$\boldsymbol{X}$ include 81 wavelength pixels, with offsets from $-40$ to
$+40$ relative to the detected spectral peak of each channel. The columns
correspond to 25 ordered LOS, namely original spatial
channels 16--40. The LCFS is sampled at 101 equally spaced arc-length
positions in the clockwise direction, starting at the point of maximum
major radius. The vector $\boldsymbol{g}$ includes the 101 \(R\)
coordinates followed by the 101 \(Z\) coordinates.

 A linear background is fitted independently
to each channel using pixels 1--5 and 76--81, subtracted, and any negative
values are set to zero. Retaining the 81 pixels gives the network
input after normalized by a single maximum over pixels 35–45 across all channels. The common intensity scale preserves relative amplitudes across channels.

For experimental spectra, the argon-line peak is located within raw
pixels 250--300 for each channel, and the same preprocessing is conducted.
Each training spectrum yields three augmented views at nominal peak
counts of 600, 2,000, and 10,000. For each view, a random background is
added and the spectrum is scaled to the selected peak count. Poisson
sampling simulates counting noise, followed by the addition of Gaussian
readout noise. The peak-aligned window is randomly shifted by up to one
pixel, with the same shift across chords. Validation and held-out testing
use unaugmented spectra (Table~\ref{tab:cnn_split}).

\begin{table}[!htb]
\centering
\caption{Synthetic-data partition shared by the main run and the ablation study.
Augmented training views
retain their original base-sample membership.}
\label{tab:cnn_split}
\begin{tabular}{lrrl}
\toprule
Subset & Base realizations & Input views & Purpose\\
\midrule
Training & 24,265 & 72,795 & Parameter updates\\
Validation & 5,201 & 5,201 & Checkpoint selection\\
Held-out test & 5,200 & 5,200 & Evaluation after selection\\
\bottomrule
\end{tabular}
\end{table}

\begin{figure}[!htb]
\centering
\includegraphics[width=\linewidth]{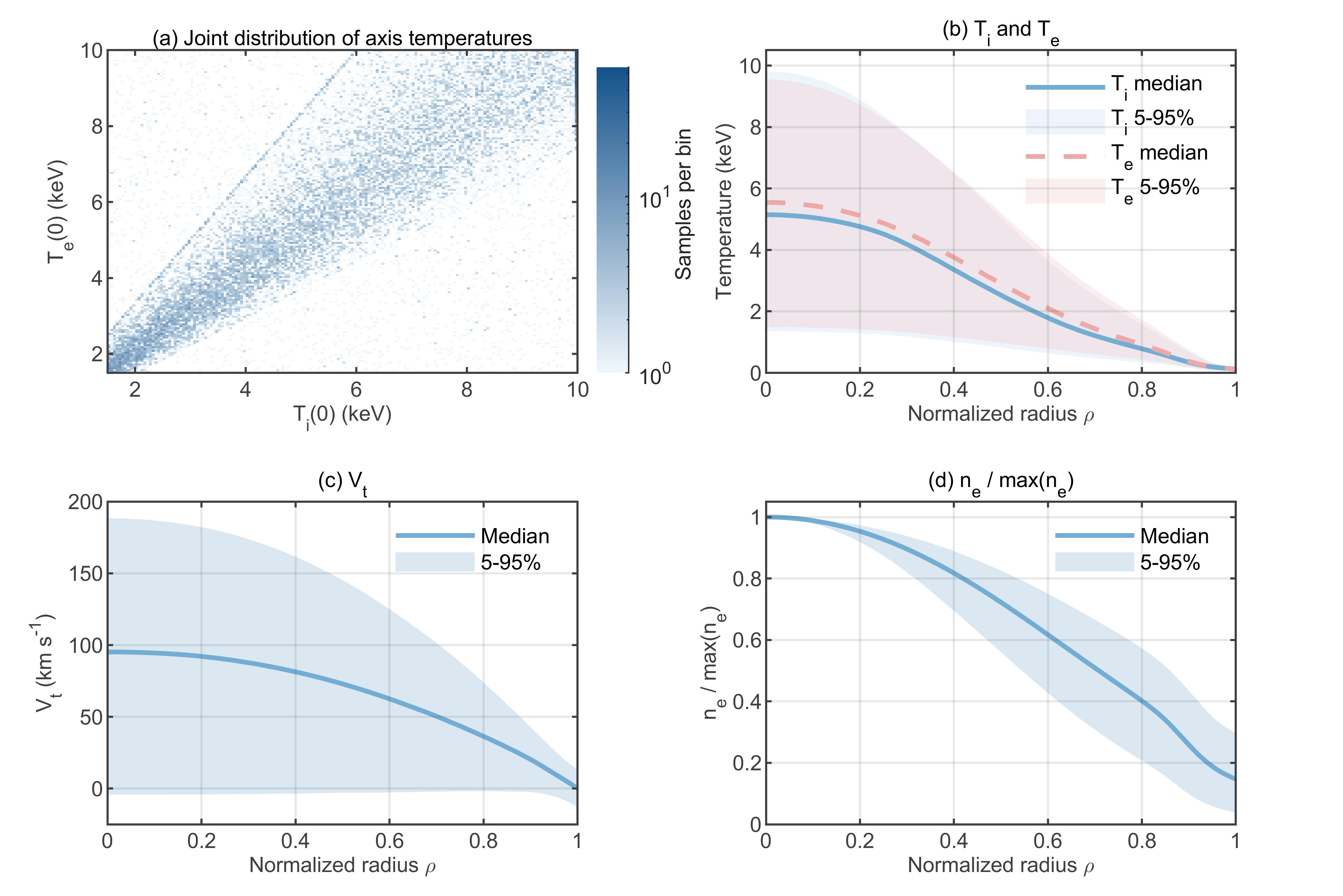}
\caption{Distribution of the prescribed profiles for the base
training realizations.}
\label{fig:cnn_profile_coverage}
\end{figure}

Figure~\ref{fig:cnn_profile_coverage} shows the distribution of the
prescribed profiles in the training subset. The joint distribution of
the axis temperatures, $T_i(0)$ and $T_e(0)$, exhibits a concentration
near the diagonal together with a wider spread of unequal temperatures.
This association reflects the prescribed sampling of the synthetic
profiles. The radial medians and percentile bands summarize the
temperature, rotation, and normalized-density profiles; the bands
describe variation among synthetic realizations rather than prediction
uncertainty. These profiles are prescribed functions used to generate
spectra. 

\subsection{Network architecture}
\label{sec:cnn_architecture}

\begin{figure}[!htb]
\centering
\includegraphics[width=\linewidth]{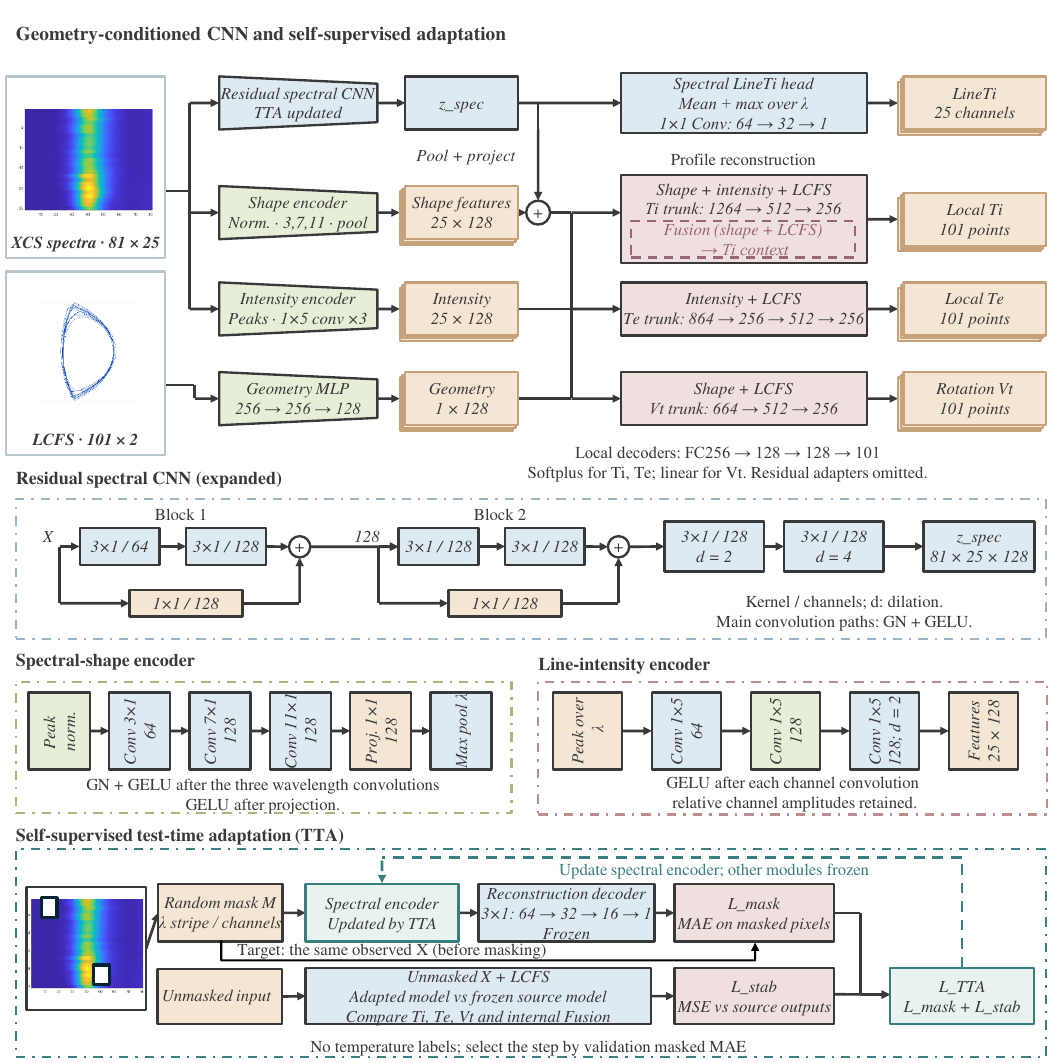}
\caption{Main information paths of the inverse CNN. The reported LineTi
is read directly from $\boldsymbol{z}_{\mathrm{spec}}$; the internal Fusion
estimate supplies auxiliary context to the local-$T_i$ reconstruction.
The profile estimators use the indicated feature combinations and return
101 radial values each. The bottom loop shows
self-supervised TTA using masked reconstruction and consistency with
the frozen source model. The dashed teal feedback denotes adaptation
of the spectral encoder, with the other modules fixed. Residual adapters and dropout
are omitted for clarity.}
\label{fig:cnn_architecture}
\end{figure}

Figure~\ref{fig:cnn_architecture} summarizes how the network combines
spectral information with the plasma boundary. Two branches distinguish
the \emph{line shape} within each channel from the \emph{intensity
distribution} across channels. The shape branch first divides each LOS
spectrum by its own peak, emphasizing spectral width and structure.
The intensity branch uses the 25 LOSs peak amplitudes on their common
normalization scale, preserving their relative spatial distribution.
A separate encoder represents the LCFS geometry. Both spectral branches
preserve the order of the viewing LOSs.

The profile estimators use these features according to their diagnostic
role. The electron-temperature estimator combines the intensity
distribution with LCFS geometry. Within the prescribed synthetic model,
this distribution contains information about the radial emissivity and
its dependence on $T_e$. The local-ion-temperature estimator additionally
uses line-shape features: spectral broadening provides temperature
information, while the intensity distribution and geometry help account
for the contributions of different emitting regions along each LOS.
The rotation estimator uses line-shape features and geometry. Separate
regression heads return $T_i(\rho)$, $T_e(\rho)$, and $V_t(\rho)$ at
101 radial points.

A residual spectral encoder retains information from the \emph{line shape}
input in a shared representation, $\boldsymbol{z}_{\mathrm{spec}}$.
It consists of two residual blocks followed by convolutions with dilation
factors two and four. A direct readout of
$\boldsymbol{z}_{\mathrm{spec}}$ gives the reported line-integrated
temperature $T_{i,\mathrm{line}}$ for each of the 25 viewing LOSs.
This readout has no explicit LCFS input. The line-integrated temperature is
supervised by the Voigt-fitting reference and is
distinct from the local $T_i(\rho)$ profile.

An additional geometry-conditioned $T_{i,\mathrm{line}}$ estimator, termed the internal
Fusion estimate, supplies auxiliary information to the local-$T_i$
reconstruction. Its output enters a conditioning path together with
spectral and geometry features; gradients are stopped at this LOS
estimate. The reported $T_{i,\mathrm{line}}$ is taken from the direct
$\boldsymbol{z}_{\mathrm{spec}}$ readout. Temperature outputs are
constrained to be nonnegative, and the rotation output is signed.
The same spectral encoder and reconstruction decoder also support the
self-supervised adaptation path shown in the figure and described in
Sec.~\ref{sec:cnn_tta}.

\subsection{Training objective and checkpoint selection}
\label{sec:cnn_training}

The inverse CNN is trained on synthetic spectra by minimizing the
following objective at epoch \(e\).
\begin{equation}
\begin{aligned}
\mathcal{L}(e)={}&\mathcal{L}_{\mathrm{profile}}
+\lambda_s(e)\mathcal{L}_{\mathrm{LineTi}}
+\mathcal{L}_{\mathrm{Fusion}}+\mathcal{L}_{\mathrm{lift}}\\
&+\lambda_d\mathcal{L}_{\mathrm{denoise}}
+\lambda_m\mathcal{L}_{\mathrm{mask}}\\
&+\frac{\lambda_f(e)}{N_b}\sum_{n=1}^{N_b}
\frac{\left\langle(\widetilde S_n-\widetilde S_n^{\mathrm{tar}})^2\right\rangle}
{\max\!\left(\left\langle(\widetilde S_n^{\mathrm{tar}})^2\right\rangle,10^{-6}\right)}.
\end{aligned}
\label{eq:cnn_loss}
\end{equation}

\(\mathcal{L}_{\mathrm{profile}}\) compares \(T_i\), \(T_e\), and \(V_t\)
with their labels using radially weighted MSEs for
profile values and their first and second radial differences. For the two
temperatures it also includes MSE at the magnetic axis. Both line results are supervised by Voigt-fitted line-integrated temperatures.
\(\mathcal{L}_{\mathrm{LineTi}}\) weights the MSE of each line , the MSE of
the each channel error, maximum channel error , and the high-temperature penalty by 1.00, 0.20,
and 0.50, respectively. The high-temperature penalty sums squared errors
for line labels of at least \(2.5\,\mathrm{keV}\) and divides by the
qualifying channel count plus one in the mini-batch. The multiplier
\(\lambda_s(e)\) increases linearly to one at epoch 5.
\(\mathcal{L}_{\mathrm{Fusion}}\) supervises the internal line estimate
with weights 0.30 and 0.05 for each channel and maximum channel errors.

\(\mathcal{L}_{\mathrm{lift}}\) uses Huber penalties for the difference
between the mean \(T_i\) over the first ten radial points and the
temperature on raw channel 23. It supervises the auxiliary increment and the
increment computed from the final \(T_i\) profile against a target based
on the true core mean and the Fusion $\mathrm{LineTi}$ estimate with its gradient
stopped. It also penalizes errors in increment differences between pairs
of spectra with similar $\mathrm{LineTi}$ temperatures and discrepancies between the
auxiliary and profile-derived increments.

\(\mathcal{L}_{\mathrm{denoise}}\) averages a smooth absolute error between
the denoised and clean spectra. \(\mathcal{L}_{\mathrm{mask}}\) averages
the absolute reconstruction error over randomly masked entries. The
decoder weights \(\lambda_d\) and \(\lambda_m\) are 0.20 and 0.10.

The last term in Eq.~\eqref{eq:cnn_loss} compares the spectrum predicted
by the frozen forward surrogate with the clean target spectrum.
The surrogate uses the predicted profiles, synthetic density, and LCFS
to generate a \(101\times 30\) spectrum.
The generated and clean target spectra are each normalized by their own
maximum, yielding \(\widetilde S_n\) and \(\widetilde S_n^{\mathrm{tar}}\).
The brackets denote an average over spectral entries, and \(N_b\) is the
mini-batch size. Gradients through the surrogate update the inverse CNN.
The weight \(\lambda_f(e)\) is zero in epochs 1--10 and increases linearly
to 0.1 at epoch 30.All reported experiments use loss weights, thresholds and warm-up schedules fixed before training.

The main model uses Adam, batches of 64, and global gradient-norm
clipping at 5~\cite{kingma2015adam}. The learning rate warms up from \(3\times10^{-5}\) to
\(3\times10^{-4}\) over three epochs. It is halved after ten epochs
without validation improvement, with a floor of \(3\times10^{-5}\)
and an early-stopping patience of 25 epochs. Model selection in the main run and all ablation runs uses a
common validation score that gives the greatest weight to the lowest
validation \(R^2\) and penalizes errors in the core \(T_i\). For
epoch \(p\), the score is defined as
\begin{equation}
\label{eq:cnn_selection}
Q_p = 0.9\min\mathcal{R}_p
    + 0.1\operatorname{mean}\mathcal{R}_p
    - 0.1E_{\mathrm{core}},
\end{equation}
where \(\mathcal{R}_p\) contains the validation \(R^2\) values for the
\(T_i\), \(T_e\), and \(V_t\) profiles and for the magnetic-axis
temperatures \(T_i(0)\) and \(T_e(0)\). For each validation realization,
the predicted and reference \(T_i\) profiles are averaged separately
over the first ten radial grid points. The RMSE between these averages
across the validation set defines \(E_{\mathrm{core}}\), expressed in keV.

\subsection{Performance on synthetic data}
\label{sec:cnn_synthetic_results}

Prediction accuracy is quantified using the coefficient of determination
(\(R^2\)) and the root-mean-square error (RMSE). For the full-profile metrics, \(R^2\) and RMSE are computed by pooling
the paired values over all evaluated radial points and realizations
within each split. 

\begin{figure}[!htb]
\centering
\includegraphics[width=\linewidth]{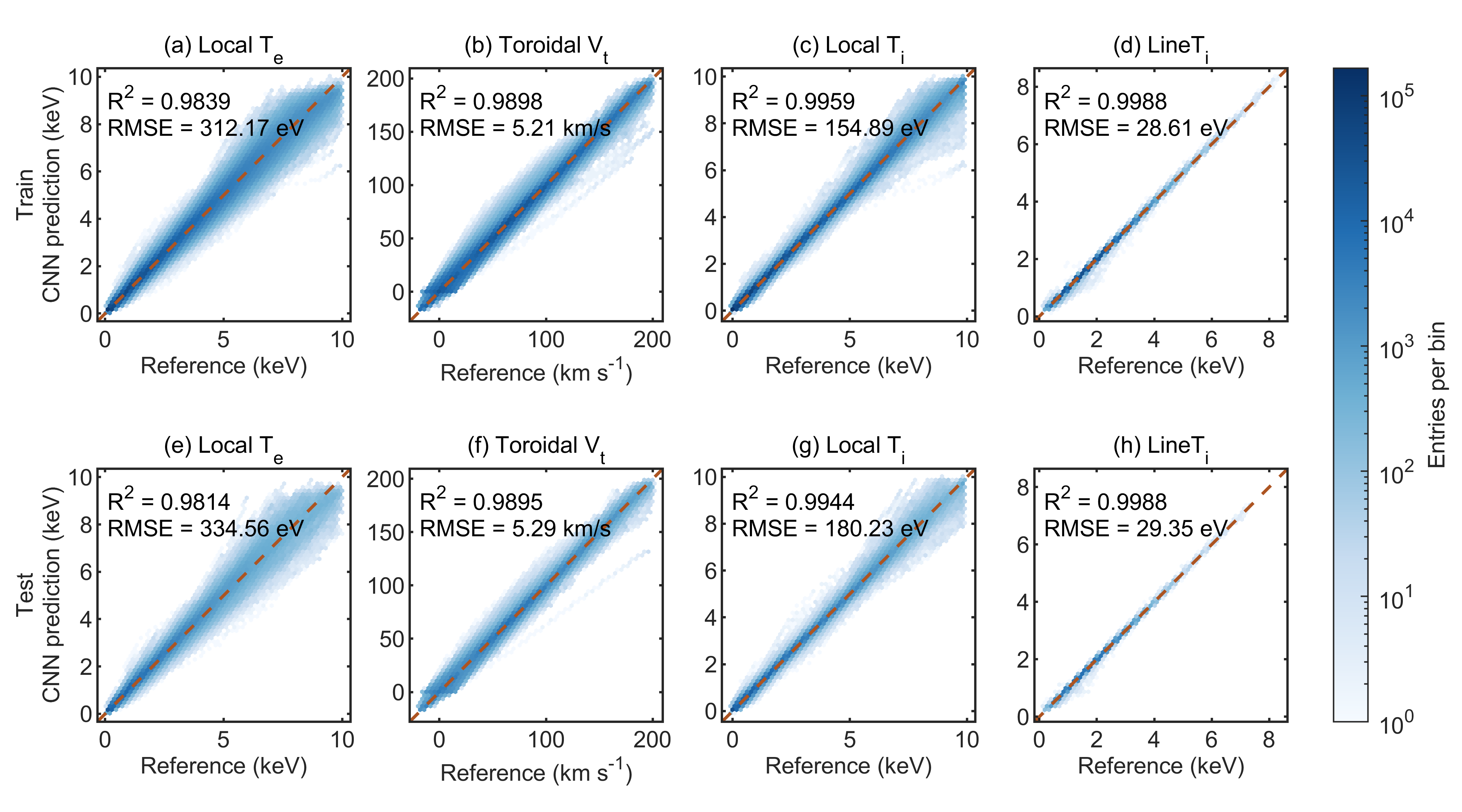}
\caption{Synthetic predictions from the epoch-98 model on the training
set (top, 24,265 realizations) and the held-out test set (bottom, 5,200
realizations). Dashed lines denote
equality, and the shared logarithmic color scale shows the number of
pairs per bin.}
\label{fig:cnn_heldout}
\end{figure}

Table~\ref{tab:cnn_validation} reports the selected checkpoint on the
validation and held-out sets. Across the 5,200 test realizations, the
local \(T_i\), local \(T_e\), and \(V_t\) profiles reach \(R^2\) values of
0.9944, 0.9814, and 0.9895. The reported spectral LineTi reaches 0.9988
with an RMSE of \(29.3\,\mathrm{eV}\). The held-out \(T_e\) RMSE
increases from \(0.3346\,\mathrm{keV}\) across the profile to
\(0.5264\,\mathrm{keV}\) at the axis. Figure~\ref{fig:cnn_heldout}
compares predicted and reference values for \(T_e\), \(V_t\), local
\(T_i\), and the reported LineTi on the training and held-out test sets.
Both sets are evaluated on unaugmented synthetic spectra.

\begin{table}[!htb]
\centering
\caption{Synthetic performance of the training, validation, and test sets.
RMSE is given in keV for temperatures and in \(\mathrm{km\,s^{-1}}\)
for \(V_t\).}
\label{tab:cnn_validation}
\begin{tabular}{@{}lrrrrrr@{}}
\toprule
& \multicolumn{2}{c}{Train} & \multicolumn{2}{c}{Validation}
  & \multicolumn{2}{c}{Test}\\
\cmidrule(lr){2-3}\cmidrule(lr){4-5}\cmidrule(lr){6-7}
Output & \(R^2\) & RMSE & \(R^2\) & RMSE & \(R^2\) & RMSE\\
\midrule
Local \(T_i\) profile & 0.9959 & 0.1549 & 0.9936 & 0.1905 & 0.9944 & 0.1802\\
Local \(T_i\) at the axis & 0.9891 & 0.2711 & 0.9816 & 0.3515 & 0.9846 & 0.3221\\
Local \(T_e\) profile & 0.9839 & 0.3122 & 0.9807 & 0.3389 & 0.9814 & 0.3346\\
Local \(T_e\) at the axis & 0.9648 & 0.4855 & 0.9556 & 0.5429 & 0.9584 & 0.5264\\
Toroidal velocity \(V_t\) & 0.9898 & 5.21 & 0.9896 & 5.26 & 0.9895 & 5.29\\
Reported LineTi & 0.9988 & 0.0286 & 0.9988 & 0.0285 & 0.9988 & 0.0293\\
Maximum reported LineTi & 0.9995 & 0.0199 & 0.9995 & 0.0197 & 0.9994 & 0.0200\\
\bottomrule
\end{tabular}
\end{table}

\subsection{Sensitivity to argon impurity transport}
\label{sec:cnn_transport}

The local emissivity of the helium-like argon resonance line is
\[
E_{16}(\rho)\propto n_e(\rho)n_{\mathrm{Ar}^{16+}}(\rho)
P_w[T_e(\rho)],
\]
where \(P_w\) is the line excitation coefficient. The impurity
transport calculation sets
\(n_{\mathrm{Ar}^{16+}}(\rho)\). A change in argon particle diffusivity
\(D\) can therefore redistribute the line emission even at fixed
\(T_e(\rho)\) and \(n_e(\rho)\).The CNN model is held fixed and evaluated on 600
synthetic spectra to assess its sensitivity to variations in argon
diffusivity. The scan comprises two temperature-profile shape.
Within each shapes, ten values of the on-axis electron temperature
\(T_e(0)\) are combined with ten values of the on-axis ion temperature
\(T_i(0)\), with both temperatures spanning 1 to \(10\,\mathrm{keV}\).
For each of the resulting 200 profile settings, one spectrum is
generated at each of three argon diffusivities, \(D=0.1\), \(1\), and
\(2\,\mathrm{m^2\,s^{-1}}\). Within each set of three spectra,
\(T_e(\rho)\), \(T_i(\rho)\), \(n_e(\rho)\), and the LCFS are held fixed, and \(V_t\) is set to zero. The
diffusivity used to generate the synthetic training spectra,
\(D_0=0.1\,\mathrm{m^2\,s^{-1}}\), serves as the baseline for the scan.

\begin{figure}[!htb]
\centering
\includegraphics[width=\linewidth]{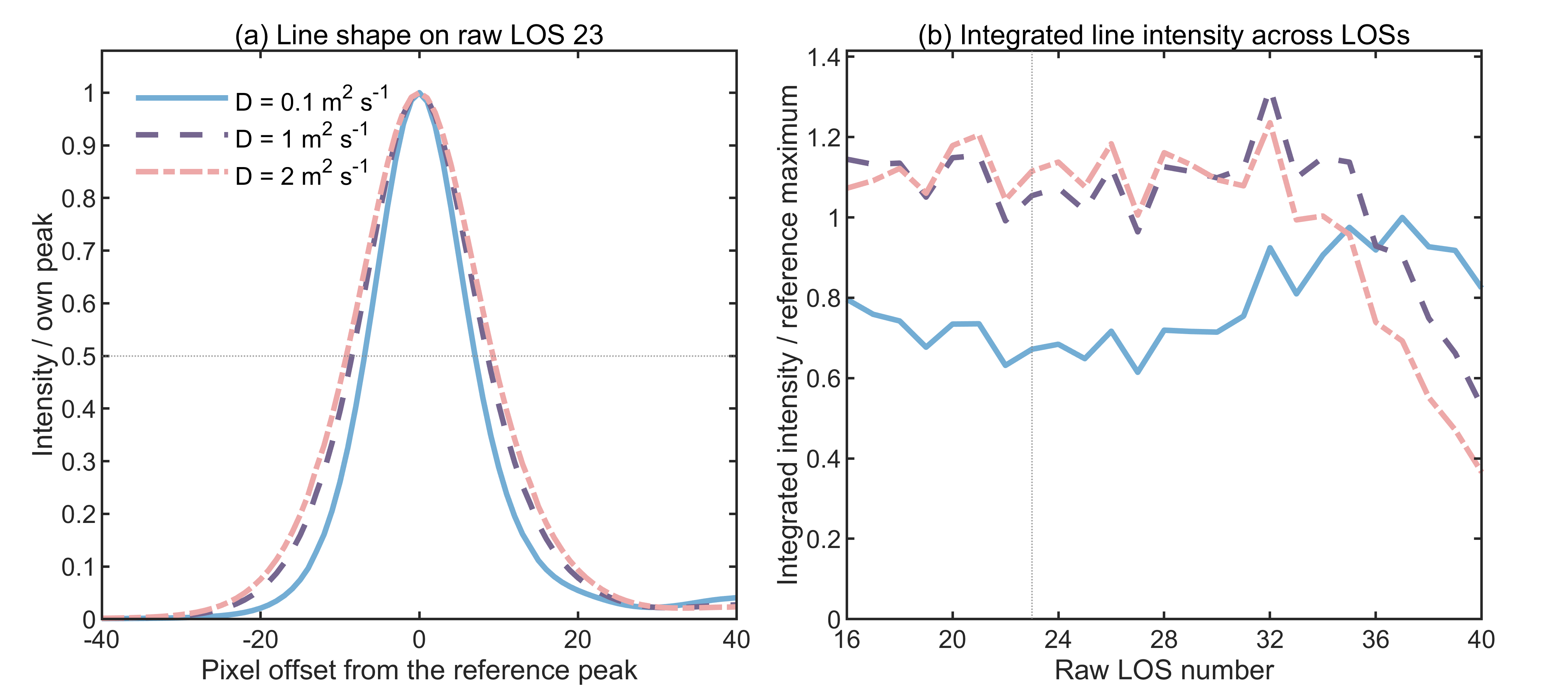}
\caption{Effect of argon diffusivity on the synthetic resonance line
for one fixed set of plasma profiles with axis \(T_e=9\,\mathrm{keV}\)
and \(T_i=8\,\mathrm{keV}\).}
\label{fig:cnn_transport_spectrum}
\end{figure}

Figure~\ref{fig:cnn_transport_spectrum} shows spectra for one synthetic
profile with axis \(T_e=9\,\mathrm{keV}\) and \(T_i=8\,\mathrm{keV}\).
Across the three cases, only \(D\) varies. The generating plasma profiles and viewing geometry remain fixed. On raw channel 23, the full width at half maximum rises
from 13.93 to 17.08 and 18.48 pixels at \(D=0.1,1,2\,\mathrm{m^2\,s^{-1}}\),
respectively. Summed over
Los No.s 16--40 and pixels 200--300, the intensity increases by
33\% at \(D=1\) and 27\% at \(D=2\) relative to \(D=0.1\).
The example illustrates changes in both the integrated line shape
and the distribution of emission across chords at fixed local temperatures.

\subsubsection{Ion temperature}

\begin{figure}[!htb]
\centering
\includegraphics[width=\linewidth]{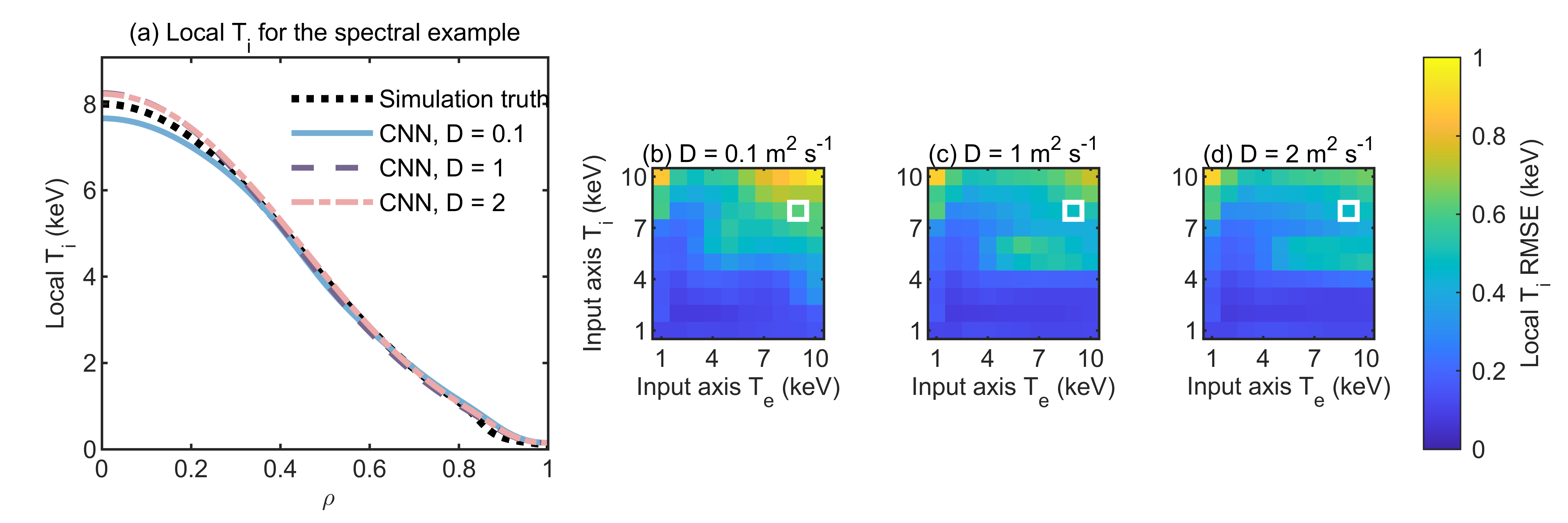}
\caption{Local ion-temperature predictions across the diffusivity scan.
(a) Generating \(T_i\) profile and CNN predictions for the example
in Fig.~\ref{fig:cnn_transport_spectrum}. Diffusivities are in
\(\mathrm{m^2\,s^{-1}}\). (b--d) Local \(T_i\) profile RMSE as a
function of generating axis \(T_e\) and \(T_i\) for the three
diffusivities. }
\label{fig:cnn_transport}
\end{figure}

Figure~\ref{fig:cnn_transport}(a) compares the synthetic local \(T_i\)
profile of the spectral example with the three CNN predictions.
The predicted axis temperatures are 7.67, 8.25, and \(8.23\,\mathrm{keV}\)
at \(D=0.1,1,2\,\mathrm{m^2\,s^{-1}}\), respectively. The maps in
Fig.~\ref{fig:cnn_transport}(b--d) show local profile RMSE at each
pair of generating axis temperatures. Each cell pools 101 radial
points from each of the two profile families. At the example
temperature pair, the two-family RMSEs are 0.618, 0.483, and
\(0.470\,\mathrm{keV}\) at the three diffusivities. The errors generally
increase with the generating \(T_i\). Pooling the \(T_i(0)=1\)--\(3\,\mathrm{keV}\)
rows over all \(T_e\) yields 0.141, 0.113, and \(0.115\,\mathrm{keV}\)
at the three diffusivities. The corresponding RMSEs for \(T_i(0)=8\)--\(10\,\mathrm{keV}\)
are 0.622, 0.534, and \(0.513\,\mathrm{keV}\). Across the full grid,
the axis RMSEs at
\(D=0.1,1,2\,\mathrm{m^2\,s^{-1}}\) are 0.310, 0.343, and
\(0.343\,\mathrm{keV}\), respectively.

Overall, argon transport has a limited effect on the CNN predictions
of local \(T_i\) over the simulated diffusivity range.

\subsubsection{Electron temperature}

The CNN prediction of local \(T_e\) is sensitive to argon diffusivity
because changes in \(D\) redistribute the relative intensities across LOS.

In the 600-spectrum scan, increasing \(D\) from 0.1 to
\(2\,\mathrm{m^2\,s^{-1}}\) decreases the predicted peak \(T_e\) in
all 180 settings with a generating peak between 2 and
\(10\,\mathrm{keV}\). The raw predictions at \(D=0.1\,\mathrm{m^2\,s^{-1}}\) serve as the
training-diffusivity baseline. For \(D=1\) and
\(2\,\mathrm{m^2\,s^{-1}}\), a separate least-squares fit to the
200 individual pairs \((P,P_{\mathrm{in}})\) estimates the increment
\(P_{\mathrm{in}}-P\) as a cubic function of the raw prediction \(P\).
The peak and profile calibration take the form
\begin{equation}
\begin{aligned}
q(P) &= \frac{P-3\,\mathrm{keV}}{3\,\mathrm{keV}},\\
\Delta P(P) &= a_0+a_1q(P)+a_2q(P)^2+a_3q(P)^3,\\
P_{\mathrm{cal}} &= P+\Delta P(P),\qquad
\widehat T_{e,\mathrm{cal}}(\rho)=
\frac{P_{\mathrm{cal}}}{P}\,\widehat T_{e,\mathrm{CNN}}(\rho).
\end{aligned}
\label{eq:cnn_te_refcal}
\end{equation}
The single multiplier \(P_{\mathrm{cal}}/P\) preserves the CNN
profile shape. Let \(h_D(P)\) denote the simulated cubic increment
at fixed \(D\). Table~\ref{tab:cnn_te_cubic_sim} lists the fits to all
200 spectra at \(D=1\) and \(2\,\mathrm{m^2\,s^{-1}}\).
\begin{table}[!htb]
\centering
\small
\caption{Coefficients of the simulated peak increment \(h_D(P)\) in
Eq.~\eqref{eq:cnn_te_refcal}. Each row uses 200 spectra at fixed
\(D\). All coefficients are in keV.}
\label{tab:cnn_te_cubic_sim}
\begin{tabular}{@{}lrrrr@{}}
\toprule
Quantity & \(D=1\,\mathrm{m^2\,s^{-1}}\) & \(D=2\,\mathrm{m^2\,s^{-1}}\)\\
\midrule
\(a_0\) & \(1.34305\;[1.188,\,1.499]\) & \(2.87646\;[2.733,\,3.020]\)\\
\(a_1\) & \(4.36802\;[3.963,\,4.773]\) & \(7.60213\;[6.825,\,8.380]\)\\
\(a_2\) & \(1.09002\;[0.287,\,1.894]\) & \(-1.28151\;[-2.360,\,-0.203]\)\\
\(a_3\) & \(-3.13506\;[-4.194,\,-2.076]\) & \(-9.12074\;[-12.623,\,-5.618]\)\\
\bottomrule
\end{tabular}
\end{table}

\begin{figure}[!htb]
\centering
\includegraphics[width=\linewidth]{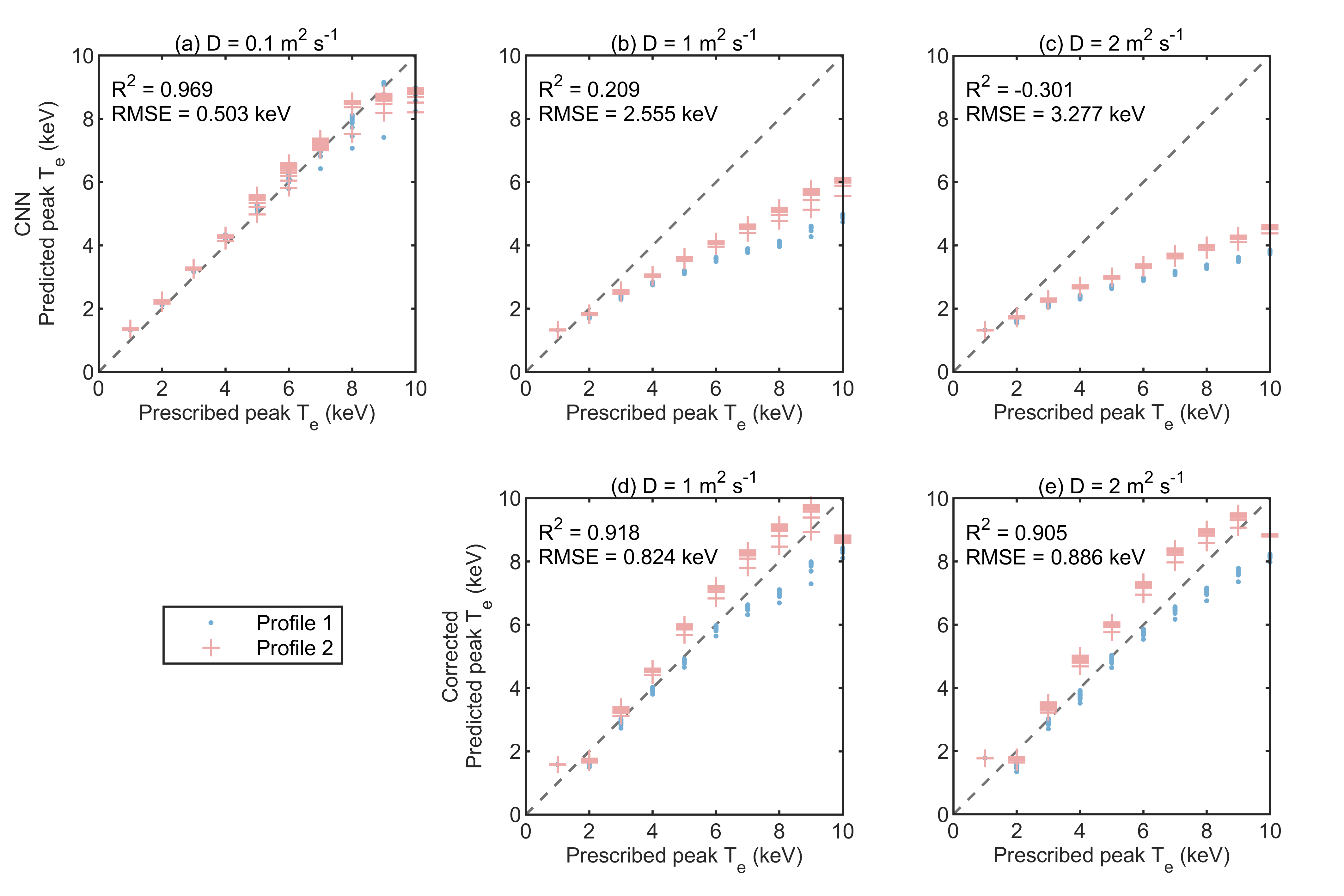}
\caption{Synthetic peak \(T_e\) at three argon diffusivities.
The top row shows the raw multi-output CNN. The bottom row shows the
correction in Eq.~\eqref{eq:cnn_te_refcal}, evaluated at held-out
generating peak temperatures.}
\label{fig:cnn_te_transport_cal}
\end{figure}

Before correction, the peak RMSE is 0.503, 2.555, and
\(3.277\,\mathrm{keV}\) at the three diffusivities. The corrected
values are 0.824, and \(0.886\,\mathrm{keV}\), with
\(R^2=0.918\), and 0.905.
The correction substantially reduces the error at larger \(D\), while
the raw CNN performs best at its training diffusivity. The scan uses
two profile families. Establishing a transport correction that
generalizes across discharges requires additional simulations spanning
a wider range of generating \(T_e\) and density profile shapes.
The paired ECE measurements below test how well the current simulated
response accounts for the observed \(T_e\) discrepancy.

\subsection{Experimental validation of local temperature profiles}
\label{sec:cnn_experimental_results}

The experimental evaluation compares the  CNN with
two temperature references on separate EAST datasets. The Abel $T_i$ dataset provides local
\(T_i\) profiles reconstructed from X-ray spectra. The ECE $T_e$ dataset
provides an independent diagnostic reference for \(T_e\). Each comparison
uses the observations available for its own reference. The spectral and LCFS inputs follow the preprocessing in
Sec.~\ref{sec:cnn_data}.

\subsubsection{Local ion temperature against Abel inversion}

The Abel-reference monitoring set contains 756 spectra from 338 EAST
discharges. For each spectrum, linear interpolation maps the 101-point local
\(T_i\) prediction to the 25 supplied Abel radii.

\begin{figure}[!htb]
\centering
\includegraphics[width=\linewidth]{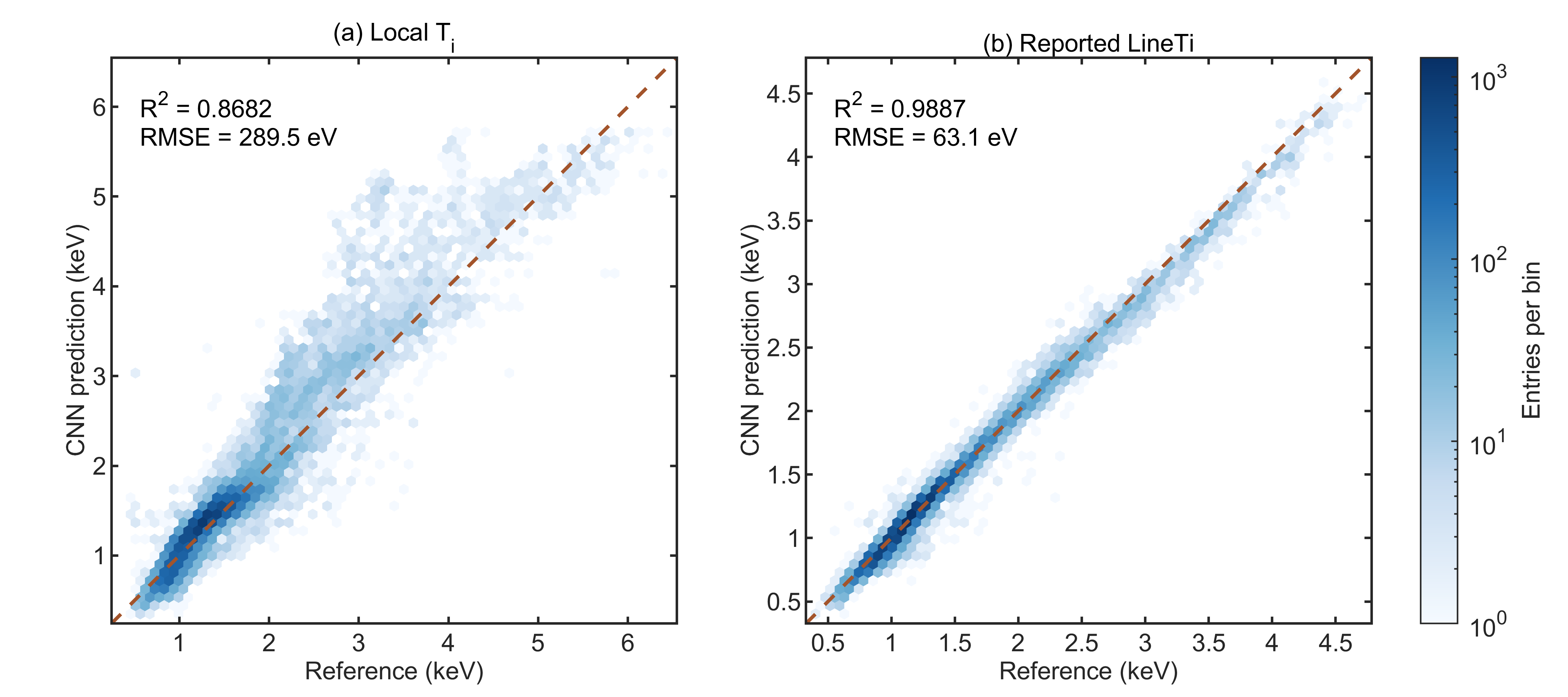}
\caption{Full-model predictions against experimental references.
Panel (a) shows local \(T_i\) at the Abel reference radii. Panel (b)
shows the reported spectral LineTi against the Voigt-fitted LOS
temperatures.}
\label{fig:cnn_experiment}
\end{figure}

\begin{figure}[!htb]
\centering
\includegraphics[width=\linewidth]{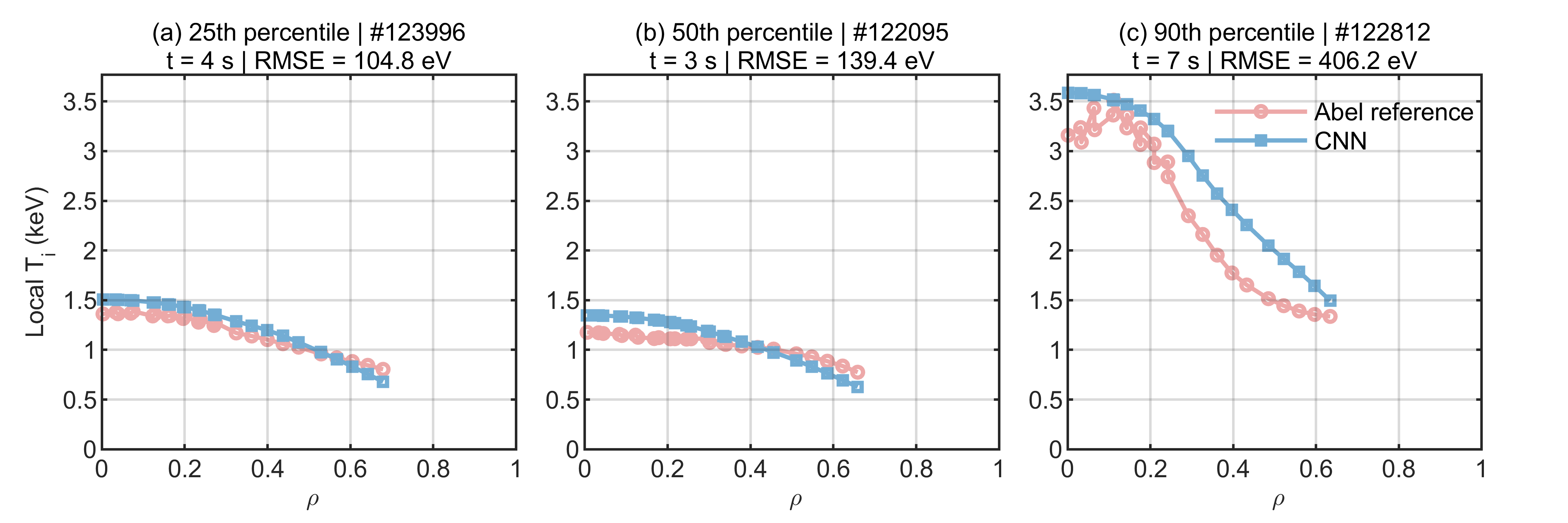}
\caption{Local \(T_i\) predictions and Abel reference profiles selected
near the 25th, 50th, and 90th percentiles of the sample-wise RMSE.}
\label{fig:cnn_profiles}
\end{figure}

Across the 18,900 pooled spectrum--radius pairs, the local \(T_i\)
comparison gives \(R^2=0.8682\) and an RMSE of \(289.5\,\mathrm{eV}\)
(Fig.~\ref{fig:cnn_experiment},
panel~a).
Figure~\ref{fig:cnn_profiles} shows profiles near the 25th, 50th,
and 90th percentiles of the per-spectrum RMSE, with errors of
104.8, 139.4, and \(406.2\,\mathrm{eV}\), respectively. The larger
error in the 90th-percentile example illustrates the variation across
individual spectra. The Abel reference is reconstructed from the
same diagnostic spectra and carries diagnostic and inversion
uncertainty. The reported statistics quantify agreement with that
reference on the set monitored during model development.

On the same spectra, spectral fitting provides a reference for LineTi.
The reported spectral readout gives \(R^2=0.9887\) and an RMSE of
\(63.1\,\mathrm{eV}\) over 18,900 spectrum--LOS pairs. The internal
Fusion estimate gives an RMSE of \(80.2\,\mathrm{eV}\) on those pairs.
This comparison supports
reporting the spectral readout as LineTi for the frozen model. The
Fusion estimate conditions the local \(T_i\) head as described in
Sec.~\ref{sec:cnn_architecture}.

\subsubsection{Electron temperature and effect of diffusion}
\label{sec:cnn_te_calibration}

\begin{figure}[!htb]
\centering
\includegraphics[width=\linewidth]{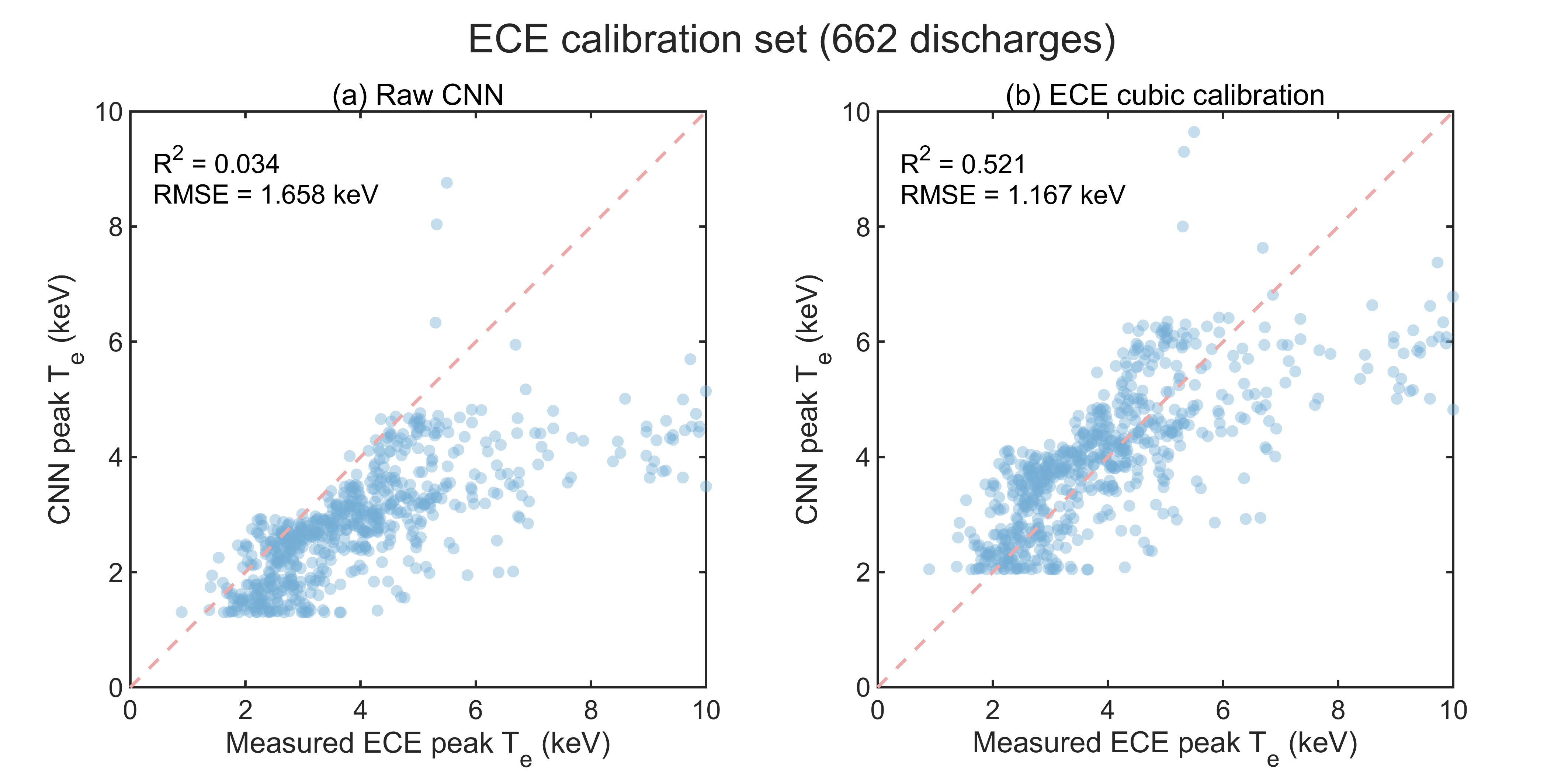}
\caption{Peak \(T_e\) on the 662 ECE calibration discharges.
(a) Raw CNN peaks. (b) Peaks after fitting the cubic to this set.
The dashed line shows equality, and both panels use equal
horizontal and vertical scales.}
\label{fig:cnn_transport_ece_fit}
\end{figure}

The ECE profiles and X-ray spectra are paired by discharge at
\(t=5\,\mathrm{s}\). The 819 discharges are used for calibration and assessment.
Each ECE peak is the maximum of the native fitted profile. Profile scores use common valid
points at \(\rho\leq0.65\) within the mapped coverage.  The split gives 662 calibration discharges
and 157 held-out discharges. The calibration estimates all four
coefficients of Eq.~\eqref{eq:cnn_te_refcal} by least squares directly
from \(P_{\mathrm{ECE}}-P\) on the 662 calibration spectra. The fit
constrains the corrected peak to increase with \(P\) over
\(0<P\leq10\,\mathrm{keV}\). The fitted coefficients are
\[
(a_0,a_1,a_2,a_3)\simeq
(1.20385,\,0.80532,\,-0.12952,\,-0.19597)\,\mathrm{keV}.
\]
On the calibration set, the peak RMSE decreases from 1.658 to
\(1.167\,\mathrm{keV}\), while \(R^2\) rises from 0.034 to 0.521
(Fig.~\ref{fig:cnn_transport_ece_fit}).

\begin{figure}[!htb]
\centering
\includegraphics[width=\linewidth]{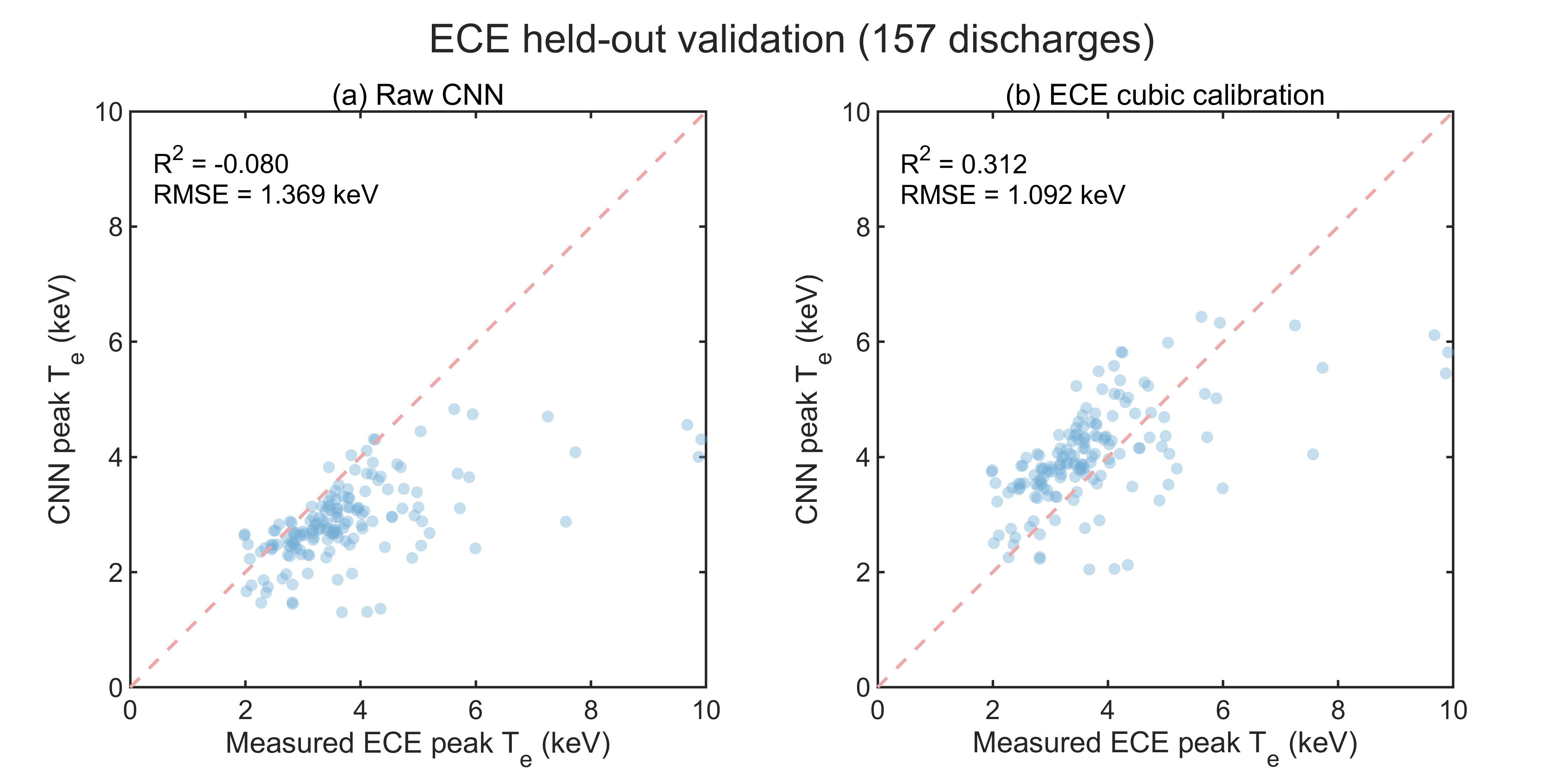}
\caption{Peak \(T_e\) on the 157 held-out ECE discharges.
(a) Raw CNN peaks. (b) Peaks after applying the cubic from the
662 calibration discharges. Both panels use the same axes as
Fig.~\ref{fig:cnn_transport_ece_fit}.}
\label{fig:cnn_transport_ece_holdout}
\end{figure}

The same coefficients apply to the 157 held-out discharges.
Peak RMSE decreases from 1.369 to \(1.092\,\mathrm{keV}\), and
\(R^2\) rises from \(-0.080\) to 0.312
(Fig.~\ref{fig:cnn_transport_ece_holdout}). Across the common valid
points at \(\rho\leq0.65\), the profile RMSE increases from 0.716
to \(0.808\,\mathrm{keV}\) (Table~\ref{tab:cnn_te_experimental_calibration}).
The calibration improves the ECE peak and axis scores. Scaling by
the peak ratio preserves the CNN radial shape, and the correction
raises the temperature too much at some other radii in the held-out
profiles.

\begin{table}[!htb]
\centering
\small
\caption{Experimental \(T_e\) comparisons using the coefficients from
the 662 ECE calibration discharges. ECE scores use the 157 held-out
discharges. TXCS scores use the same 756 observations as the
local \(T_i\) comparison, with the earlier argon \(T_e\) CNN as
reference. RMSE is in keV. Profile scores pool common valid points
at \(\rho\leq0.65\).}
\label{tab:cnn_te_experimental_calibration}
\begin{tabular}{@{}llrrrrrr@{}}
\toprule
& & \multicolumn{2}{c}{Peak} & \multicolumn{2}{c}{Axis}
    & \multicolumn{2}{c}{Profile}\\
\cmidrule(lr){3-4}\cmidrule(lr){5-6}\cmidrule(l){7-8}
Reference & Calibration & RMSE & \(R^2\) & RMSE & \(R^2\) & RMSE & \(R^2\)\\
\midrule
ECE & Raw & 1.369 & \(-0.080\) & 1.368 & \(-0.078\) & 0.716 & 0.603\\
& Cubic & 1.092 & 0.312 & 1.093 & 0.312 & 0.808 & 0.494\\
\addlinespace
Te-CNN & Raw & 1.117 & \(-7.551\) & 1.110 & \(-7.394\) & 1.108 & \(-1.920\)\\
& Cubic & 0.809 & \(-3.488\) & 0.806 & \(-3.432\) & 0.645 & 0.012\\
\bottomrule
\end{tabular}
\end{table}

\subsubsection{Effective argon diffusivity from the raw CNN response}
\label{sec:cnn_effective_diffusivity}

\begin{figure}[!htb]
\centering
\includegraphics[width=\linewidth]{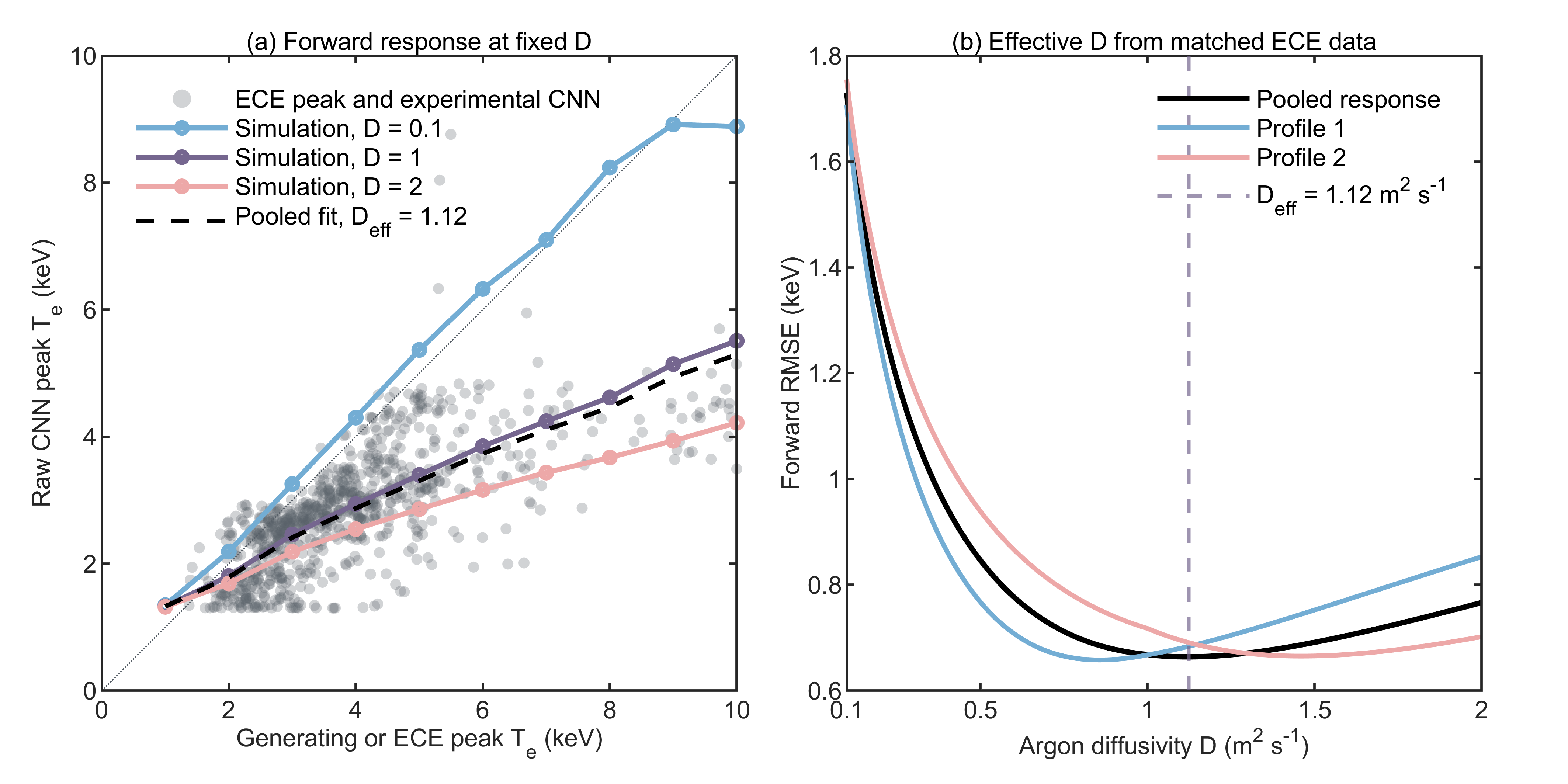}
\caption{Effective diffusivity from the raw simulated and experimental
CNN responses. (a) Simulated CNN peaks at fixed generating \(T_e\)
for \(D=0.1,1,2\,\mathrm{m^2\,s^{-1}}\), overlaid with experimental
raw CNN peaks at the measured ECE temperatures. (b) Forward RMSE
across 818 paired discharges. The vertical line marks the minimum
of the pooled response.}
\label{fig:cnn_transport_ece}
\end{figure}

Figure~\ref{fig:cnn_transport_ece}(a) shows how the raw CNN peak
changes with the generating \(T_e\) peak at each simulated \(D\).
The paired experimental points use the measured ECE peak as the
horizontal coordinate and the raw CNN peak from the measured
spectrum as the vertical coordinate. For each discharge and each
trial \(D\), \(F(P_{\mathrm{ECE},i},D)\) gives the raw CNN peak
expected from the simulations. The comparison uses the experimental
raw peak \(P_i\).

The effective diffusivity minimizes the forward RMSE with ECE peaks in the simulated
\(1\)--\(10\,\mathrm{keV}\) range. The objective is
\[
\mathrm{RMSE}_{\mathrm{forward}}(D)=
\left[\frac{1}{N}\sum_{i=1}^{N}
\bigl(F(P_{\mathrm{ECE},i},D)-P_i\bigr)^2\right]^{1/2}.
\]
The errors at \(D=0.1,1,2\,\mathrm{m^2\,s^{-1}}\) are 1.730, 0.668,
and \(0.766\,\mathrm{keV}\). The pooled response reaches a minimum of
\(0.664\,\mathrm{keV}\) at \(D_{\mathrm{eff}}\simeq
1.12\,\mathrm{m^2\,s^{-1}}\) (Fig.~\ref{fig:cnn_transport_ece}(b)).

\subsubsection{Transfer of the ECE calibration to the common TXCS sample}

The transfer test applies the coefficients from the 662 ECE
calibration discharges to the same 756 TXCS spectra from 338
discharges as the local \(T_i\) comparison. The TXCS and ECE samples
have disjoint discharge numbers. The earlier argon \(T_e\)-only CNN
provides the reference at the same discharge and time, with each
network using its own spectral preprocessing \cite{lin2025electron}.
The comparison uses common valid profile points at \(\rho\leq0.65\).
The peak scores use maxima on that common support, and the calibration
multiplier uses the full multi-output CNN profile. Over the 49,894
paired radial points, the RMSE relative to the earlier CNN decreases
from 1.108 to \(0.645\,\mathrm{keV}\), and the pooled \(R^2\)
increases from \(-1.920\) to 0.012.

\begin{figure}[htpb]
\centering
\includegraphics[width=\linewidth]{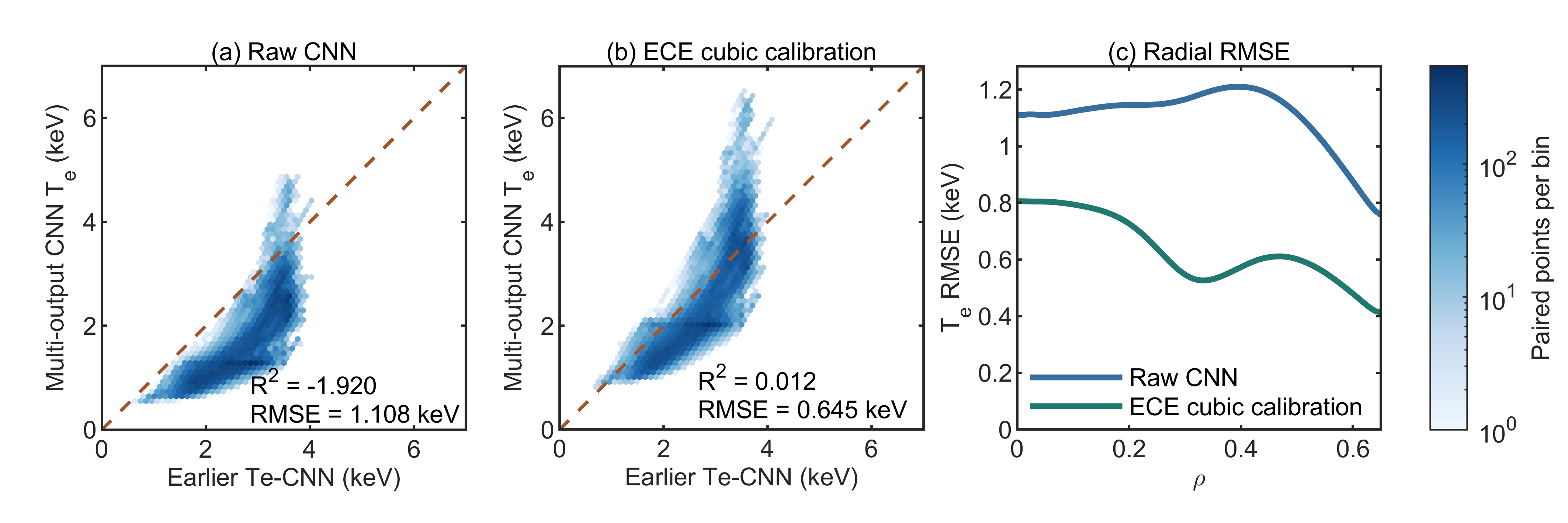}
\caption{Transfer of the ECE-only cubic to 756 TXCS spectra.
(a,b) Raw and calibrated \(T_e\) values at all 49,894 common radial
points against the earlier \(T_e\)-only CNN. The panels share
temperature limits and a logarithmic count scale.
(c) RMSE against the earlier CNN at each radius.}
\label{fig:cnn_transport_txcs}
\end{figure}

\subsection{Temperature profiles for EAST discharge \#136377}
\label{sec:cnn_shot136377}

\begin{figure}[!htb]
\centering
\includegraphics[width=\linewidth]{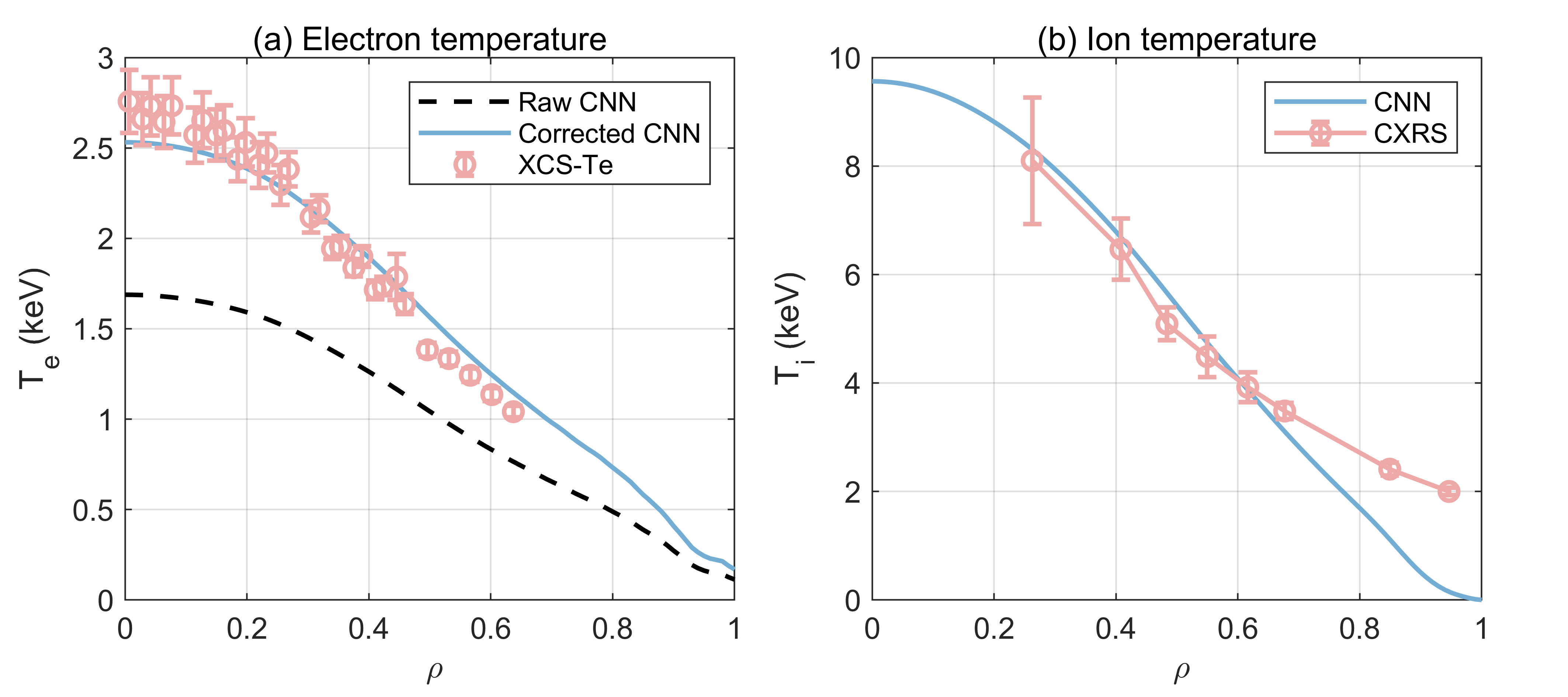}
\caption{Radial temperature profiles for EAST discharge \#136377 at 3.8 s.
(a) Raw and cubic-corrected CNN \(T_e\) profiles compared with XCS-derived
\(T_e\) values. (b) CNN \(T_i\) profile compared with CXRS measurements.}
\label{fig:cnn_shot136377}
\end{figure}

Figure~\ref{fig:cnn_shot136377}(a) shows that the cubic correction brings
the CNN \(T_e\) profile closer to the XCS-derived values over the radial
range covered by the measurements. In Fig.~\ref{fig:cnn_shot136377}(b),
the CNN \(T_i\) profile broadly follows the charge-exchange recombination
spectroscopy (CXRS) measurements at intermediate radii but drops too
outermost CXRS points and approaches zero at \(\rho=1\), while the
outermost CXRS point is still about \(2\,\mathrm{keV}\) at
\(\rho\simeq0.95\). The line-integrated XCS spectra 
provide limited sensitivity to local \(T_i\) near the plasma boundary,
leaving the edge profile weakly constrained.

\subsection{Shot-held-out ion-temperature assessment and test-time adaptation}
\label{sec:cnn_tta}

The 338 discharges in the experimental monitoring sample are divided
into disjoint adaptation, validation and test partitions with 204, 67
and 67 discharges (452, 160 and 144 spectra), respectively. The epoch-98
checkpoint is selected on synthetic validation data before this
assessment. On the 144 test spectra, the frozen CNN gives
\(R^2=0.8892\) and an RMSE of \(265.8\,\mathrm{eV}\) for local \(T_i\)
against Abel inversion over 3,600 spectrum--radius pairs. The direct
spectral readout gives \(R^2=0.9883\) and an RMSE of \(67.5\,\mathrm{eV}\)
for line- \(T_i\) against Voigt fitting over 3,600 spectrum and line- \(T_i\) pairs.

For test-time adaptation (TTA), the model reconstructs masked entries
of the experimental spectra and penalizes deviations in its profile
outputs and internal Fusion estimate from the frozen model. Only the
learnable normalization parameters in the late spectral encoder are
updated. The masked reconstruction error on the validation partition
selects the adaptation step. The adaptation and its selection use
spectral inputs without temperature reference labels. On the test
partition, the adaptation reduces the masked reconstruction error from
0.07606 to 0.07587 in normalized intensity units. The local \(T_i\)
RMSE changes from 265.8 to \(265.0\,\mathrm{eV}\), while the $T_{i,\mathrm{line}}$ RMSE
changes from 67.5 to \(69.0\,\mathrm{eV}\). The frozen model already
gives similar agreement with the experimental temperature references.

\subsection{Ablation study}
\label{sec:cnn_ablation}

For the ablation study, a separate full-architecture control
and three variants from random initialization for 150 epochs are trained.
The four runs use the same synthetic splits, training views, and seed.
After the three-epoch warm-up they use a fixed learning rate of
\(3\times10^{-4}\). Each ablation
changes one component. The first sets \(\lambda_f=0\). The second
disables direct $\mathrm{LineTi}$ supervision of the spectral latent
representation. The third removes the LCFS correction from the Fusion
$\mathrm{LineTi}$ readout and retains LCFS conditioning for the local
profiles. The same validation score $Q_p$ in
Eq.~\eqref{eq:cnn_selection} is applied to the saved histories of all four runs.
The selected epochs remain 48, 101, 48, and 90, respectively.
This avoids requiring a spectral LineTi metric from the variant in which
that supervision is disabled. Reported LineTi always denotes the
$\boldsymbol{z}_{\mathrm{spec}}$ readout; it is marked unavailable for
that variant, while its local profiles remain part of the comparison.

\begin{table}[!htb]
\centering
\small
\caption{Ablation results. Synthetic \(R^2\) values are evaluated on the
5,200 held-out realizations. Experimental RMSEs in eV use the same 756
monitoring samples for all four runs.}
\label{tab:cnn_ablation}
\begin{tabular}{@{}lrrrrrrr@{}}
\toprule
& & \multicolumn{4}{c}{Synthetic test \(R^2\)}
  & \multicolumn{2}{c}{Experimental RMSE (eV)}\\
\cmidrule(lr){3-6}\cmidrule(l){7-8}
Condition & Epoch & \(T_i\) & \(T_e\) & \(V_t\) & \(T_{i,\mathrm{line}}\)
    & \(T_i\) & \(T_{i,\mathrm{line}}\)\\
\midrule
Ablation control & 48 & 0.9925 & 0.9809 & 0.9878 & 0.9967 & 262.0 & 66.6\\
No surrogate loss & 101 & 0.9932 & 0.9802 & 0.9904 & 0.9986 & 317.2 & 67.4\\
No  $\mathrm{LineTi}$ supervision & 48 & 0.9919 & 0.9803 & 0.9877 & --- & 265.1 & ---\\
No auxiliary LCFS correction & 90 & 0.9935 & 0.9803 & 0.9889 & 0.9990 & 293.8 & 60.1\\
\bottomrule
\end{tabular}
\end{table}
\section{Conclusions}
\label{sec:conclusions}

The EAST synthetic diagnostic maps local plasma profiles to detector
spectra through argon transport, emission, LOS integration and a
ray-traced instrument response. The synthetic spectra and their
generating profiles provide supervision for an inverse network.
The network receives the corresponding LCFS with each spectrum
during training and inference, so the reconstruction can account
for changes in plasma shape.

On 5,200 held-out synthetic realizations, the local \(T_i\) estimates
yield a pooled \(R^2\) of 0.9944 and an RMSE of
\(0.1802\,\mathrm{keV}\) relative to the targets on the training scale.
Across 756 TXCS spectra from 338 discharges, the frozen network
gives an RMSE of \(289.5\,\mathrm{eV}\) and \(R^2=0.8682\) against
Abel-inverted local \(T_i\). The separately reported LineTi gives
an RMSE of \(63.1\,\mathrm{eV}\) against Voigt fits. Both references
derive from the same TXCS spectra. On the subset of 144 spectra
from 67 discharges held out from test-time adaptation, the frozen
local \(T_i\) estimate gives an RMSE of \(265.8\,\mathrm{eV}\)
against the Abel reference. In a separate ablation on the full
756-spectrum set, removing the LCFS correction from the
auxiliary LineTi estimate raises the local \(T_i\) RMSE from 262.0
to \(293.8\,\mathrm{eV}\), with the LCFS input to the local profile
estimator in place.

In the zero-rotation synthetic benchmark, the Bayesian posterior
mean follows the prescribed core \(T_i\) more closely than the
Abel reconstruction and misses part of the steep outer temperature
drop. On the same 756 experimental observations as the \(T_i\)
comparison, the ECE calibration reduces the \(T_e\) profile RMSE
relative to the earlier argon CNN from 1.108 to \(0.645\,\mathrm{keV}\)
at \(\rho\leq0.65\). On the separate ECE holdout, peak calibration
improves peak agreement and increases the radial-profile error.
On EAST, the agreement with Abel profiles on test discharges supports
synthetic training for single-pass local \(T_i\) reconstruction.
The same development procedure can prepare an inverse model before
experimental training pairs are available on a new spectrometer.

A next step is to use radially varying argon diffusivity \(D(\rho)\)
and convection velocity \(v(\rho)\) as STRAHL inputs when generating
the training spectra. Sampling these transport profiles alongside the
background density and temperature profiles would broaden the range
of argon emissivity distributions represented during training.
Comparisons with ECE on discharges from operating regimes held out of
calibration would test whether the expanded training set improves
\(T_e\) reconstruction across transport conditions.

\ack{
We thank the staff members at EAST (https://cstr.cn/31130.
02.EAST), for providing technical support and assistance
in data collection and analysis. The work is partially
supported by the National Magnetic Confinement Fusion
Science of China (Nos. 2024YFE03200002), the National
Natural Science Foundation of China (Nos. U23A2077),
the Comprehensive Research Facility for Fusion Technology
Program of China (No. 2018-000052-73-01-001228), Major
Science and Technology Infrastructure Maintenance and
Reconstruction Projects of the Chinese Academy of Sciences
(2021).}





\bibliographystyle{iopart-num}
\bibliography{references}

@Article{Ronchi2008,
  author    = {Ronchi, E. and Conroy, S. and Sundén, E. A. and Ericsson, G. and Hjalmarsson, A. and Hellesen, C. and Johnson, M. G. and Weiszflog, M. and},
  journal   = {Review of Scientific Instruments},
  title     = {A neural networks framework for real-time unfolding of neutron spectroscopic data at JET},
  year      = {2008},
  issn      = {1089-7623},
  month     = {Oct},
  number    = {10},
  volume    = {79},
  doi       = {10.1063/1.2953492},
  publisher = {AIP Publishing},
}

@inproceedings{nair2010rectified,
  title={Rectified Linear Units Improve Restricted Boltzmann Machines},
  author={Nair, Vinod and Hinton, Geoffrey E.},
  booktitle={Proceedings of the 27th International Conference on Machine Learning},
  pages={807--814},
  year={2010}
}

@Article{Cotter2013,
  author    = {Cotter, S. L. and Roberts, G. O. and Stuart, A. M. and White, D.},
  journal   = {Statistical Science},
  title     = {MCMC Methods for Functions: Modifying Old Algorithms to Make Them Faster},
  year      = {2013},
  issn      = {2168-8745},
  month     = {Aug},
  number    = {3},
  pages     = {424--446},
  volume    = {28},
  doi       = {10.1214/13-sts421},
  publisher = {Institute of Mathematical Statistics},
}

@inproceedings{dugas2000incorporating,
  title={Incorporating Second-Order Functional Knowledge
         for Better Option Pricing},
  author={Dugas, Charles and Bengio, Yoshua and
          Belisle, Francois and Nadeau, Claude and
          Garcia, Rene},
  booktitle={Advances in Neural Information Processing Systems},
  volume={13},
  pages={472--478},
  year={2000}
}

@Article{Clayton2013,
  author    = {Clayton, D J and Tritz, K and Stutman, D and Bell, R E and Diallo, A and LeBlanc, B P and Podestà, M},
  journal   = {Plasma Physics and Controlled Fusion},
  title     = {Electron temperature profile reconstructions from multi-energy SXR measurements using neural networks},
  year      = {2013},
  issn      = {1361-6587},
  month     = {Aug},
  number    = {9},
  pages     = {095015},
  volume    = {55},
  doi       = {10.1088/0741-3335/55/9/095015},
  publisher = {IOP Publishing},
}

@Article{Kwak2026,
  author    = {Kwak, Sehyun and Krychowiak, M. and De Bock, M. and Serov, S. and Svensson, J.},
  journal   = {Nuclear Fusion},
  title     = {Bayesian modelling for the visible spectroscopy reference system at ITER},
  year      = {2026},
  issn      = {1741-4326},
  month     = {Apr},
  number    = {5},
  pages     = {056021},
  volume    = {66},
  doi       = {10.1088/1741-4326/ae5722},
  publisher = {IOP Publishing},
}

@Article{Shi2010,
  author    = {Shi, Yuejiang and Wang, Fudi and Wan, Baonian and Bitter, Manfred and Lee, Sanggon and Bak, Jungyo and Hill, Kennith and Fu, Jia and Li, Yingying and Zhang, Wei and Ti, Ang and Ling, Bili},
  journal   = {Plasma Physics and Controlled Fusion},
  title     = {Imaging x-ray crystal spectrometer on EAST},
  year      = {2010},
  issn      = {1361-6587},
  month     = {jul},
  number    = {8},
  pages     = {085014},
  volume    = {52},
  doi       = {10.1088/0741-3335/52/8/085014},
  publisher = {IOP Publishing},
}

@Article{Motoshi2010,
  author    = {GOTO, Motoshi and MORITA, Shigeru},
  journal   = {Plasma and Fusion Research},
  title     = {Simultaneous Measurement of Electron and Ion Temperatures with Helium-like Argon X-Ray Spectrum},
  year      = {2010},
  issn      = {1880-6821},
  pages     = {S1040--S1040},
  volume    = {5},
  doi       = {10.1585/pfr.5.s1040},
  publisher = {Japan Society of Plasma Science and Nuclear Fusion Research},
}

@article{Chilenski2018,
  author    = {Chilenski, M. A. and Greenwald, M. J. and Marzouk, Y. M. and Rice, J. E. and White, A. E.},
  journal   = {Review of Scientific Instruments},
  title     = {Efficient design and verification of diagnostics for impurity transport experiments},
  year      = {2018},
  issn      = {1089-7623},
  month     = {jan},
  number    = {1},
  volume    = {89},
  doi       = {10.1063/1.4997251},
  publisher = {AIP Publishing},
pages     = {013504},
}

@article{Imbeaux2015,
  author    = {Imbeaux, F. and Pinches, S.D. and Lister, J.B. and Buravand, Y. and Casper, T. and Duval, B. and Guillerminet, B. and Hosokawa, M. and Houlberg, W. and Huynh, P. and Kim, S.H. and Manduchi, G. and Owsiak, M. and Palak, B. and Plociennik, M. and Rouault, G. and Sauter, O. and Strand, P.},
  journal   = {Nuclear Fusion},
  title     = {Design and first applications of the ITER integrated modelling \& analysis suite},
  year      = {2015},
  issn      = {1741-4326},
  month     = {oct},
  number    = {12},
  pages     = {123006},
  volume    = {55},
  doi       = {10.1088/0029-5515/55/12/123006},
  publisher = {IOP Publishing},
}

@article{Ida2008,
  author    = {Ida, K. and Sakamoto, Y. and Takenaga, H. and Oyama, N. and Itoh, K. and Yoshinuma, M. and Inagaki, S. and Kobuchi, T. and Isayama, A. and Suzuki, T. and Fujita, T. and Matsunaga, G. and Koide, Y. and Yoshida, M. and Ide, S. and Kamada, Y.},
  journal   = {Physical Review Letters},
  title     = {Transition between Internal Transport Barriers with Different Temperature-Profile Curvatures in JT-60U Tokamak Plasmas},
  year      = {2008},
  issn      = {1079-7114},
  month     = {July},
  number    = {5},
  pages     = {055003},
  volume    = {101},
  doi       = {10.1103/physrevlett.101.055003},
  publisher = {American Physical Society (APS)},
}

@article{Fischer2020,
  author    = {Fischer, R. and Giannone, L. and Illerhaus, J. and McCarthy, P. J. and McDermott, R. M. and ASDEX Upgrade Team},
  journal   = {Fusion Science and Technology},
  title     = {Estimation and Uncertainties of Profiles and Equilibria for Fusion Modeling Codes},
  year      = {2020},
  issn      = {1943-7641},
  month     = {Nov},
  number    = {8},
  pages     = {879--893},
  volume    = {76},
  doi       = {10.1080/15361055.2020.1820794},
  publisher = {Informa UK Limited},
}

@article{Lee2026,
  author    = {Lee, Young-Hoon and Lee, Chanyoung and Kim, Hyun-Seok and Woo, Minho and Hahn, Sang-Hee and Kim, S.S. and Kwon, Jae-Min},
  journal   = {Fusion Engineering and Design},
  title     = {Development of a neural network-based surrogate model for neutral beam injection in KSTAR},
  year      = {2026},
  issn      = {0920-3796},
  month     = {Dec},
  pages     = {116065},
  volume    = {233},
  doi       = {10.1016/j.fusengdes.2026.116065},
  publisher = {Elsevier BV},
}

@article{Lyu2016,
  author    = {Lyu, B. and Chen, J. and Hu, R. J. and Wang, F. D. and Li, Y. Y. and Fu, J. and Shen, Y. C. and Bitter, M. and Hill, K. W. and Delgado-Aparicio, L. F. and Pablant, N. and Lee, S. G. and Ye, M. Y. and Shi, Y. J. and Wan, B. N.},
  journal   = {Review of Scientific Instruments},
  title     = {Measurement of helium-like and hydrogen-like argon spectra using double-crystal X-ray spectrometers on EAST},
  year      = {2016},
  issn      = {1089-7623},
  month     = {aug},
  number    = {11},
  volume    = {87},
  doi       = {10.1063/1.4960504},
  publisher = {AIP Publishing},
pages     = {11E326},
}

@article{Mazon2025,
  author    = {Mazon, D. and Vayakis, G. and Walsh, M. and Yun, G. and Hong, S.-H. and Peterson, B. and Aumeunier, M.H. and Bultel, A. and Klepper, C. and Rasmussen, D. and Choi, H. and Grisolia, C. and Kim, K. and Oh, S. and Sun, C. and Scholz, M. and Esposito, B. and Marocco, D. and Belli, F. and Bertalot, L. and Coriton, B. and Ginv, V. and Gin, D. and Dankowski, J. and Hjalmarsson, A. and Krasilnikov, V. and Ericsson, G. and Tardochi, M. and Rigamonti, D. and Nocente, M. and Garcia-Munoz, M. and Ishikawa, M. and Cheon, M. and Jo, J. and Zoletnik, S. and Asztalos, O. and Bandyopadhay, M. and Bharathi, P. and de Bock, M. and Ford, O. and von Hellermann, M.G. and Johnson, D.W. and Ko, J. and Menmuir, S. and Mertens, Ph. and Nielsen, A.H. and Pokol, G.I. and Serov, S.V. and Singh, M.J. and Tugarinov, S.N. and Vyas, G.L. and O’Mullane, M.G. and Zhang, Ling and Barnsley, R. and Tieulent, R. and Colette, D. and Neverov, V.S. and Scannell, R. and Liu, H. and Mukhin, E. and Yatsuka, E. and Gorbunov, A. and Giudicotti, L. and Kurskiev, G. and Chen, J. and Van Zeeland, M.A. and Finkenthal, D. and Imazawa, R. and Brower, D. and Sirinelli, A. and Akiyama, T. and Carlstrom, T. and Lesher, M. and Watts, C. and Bassan, M. and Austin, M. and Korsholm, S.B. and Liu, Y. and Danani, S. and Muscatello, C. and Rowan, W.L. and Vershkov, V. and Wang, G. and Xie, J.L. and Zerbini, M. and Zhu, Y.L. and Ďuran, I. and Gusarov, A. and Vukolov, K. and Litnovsky, A. and Moser, L. and Babinov, N. and Dmitriev, A. and Kim, B. and Marot, L. and Razdobarin, A. and Rogov, A. and Samsonov, D. and Seon, C. and Soni, K. and Yan, R. and de Baar, M.R. and Zabeo, L. and Schneider, M. and Blanken, Th. and Bosman, Th. and Ravensbergen, T. and van de Boorn, B. and Orrico, C. and Fischer, R. and Bock, A. and Denk, S.S. and Medvedeva, A. and Salewski, M. and Stieglitz, D.},
  journal   = {Nuclear Fusion},
  title     = {Diagnostics: Chapter 8 of the special issue: on the path to tokamak burning plasma operation},
  year      = {2025},
  issn      = {1741-4326},
  month     = {oct},
  number    = {11},
  pages     = {113001},
  volume    = {65},
  doi       = {10.1088/1741-4326/adfc7c},
  publisher = {IOP Publishing},
}

@article{Loarte2025,
  author    = {Loarte, A and Pitts, R A and Wauters, T and Nunes, I and de Vries, P and Kim, S H and Köchl, F and Polevoi, A and Lehnen, M and Artola, J and Jachmich, S and Pshenov, A and Bai, X and Carvalho, I S and Dubrov, M and Gribov, Y and Schneider, M and Zabeo, L and Bonnin, X and Pinches, S D and Poli, F and Lopez, G Suarez and Merola, M and Escourbiac, F and Hunt, R and Chen, L and Boilson, D and Veltri, P and Casal, N and Preynas, M and Mukherjee, A and Helou, W and Kazarian, F and Willms, S and Bonnet, I and Michling, R and Giancarli, L and van der Laan, J and Walsh, M and Udintsev, V and Reichle, R and Vayakis, G and Fossen, A and Turnyanskiy, M and Becoulet, A and Kamada, Y and Zhuang, G and Xu, G and Gong, X and Huang, J and Jia, M and Ding, R and Qian, J and Sun, Y and Yang, Q and Zhang, L and Xu, M and Zhang, L and Brezinsek, S and Stober, J and Hobirk, J and Rimini, F and Garcia, J and Rao, S L and Ghosh, J and Sharma, D and Magesh, B and Bhattacharya, R P and Matsunaga, G and Urano, H and Hirose, T and Ogawa, K and Motojima, G and Sung, C K and Lee, H H and Park, J K and Cheon, M S and Jeon, Y M and Konovalov, S and Lebedev, S and Kirneva, N and Kashchuk, Y and Bakharev, N and Chen, X and Bortolon, A and Casali, L and Maingi, R and Turco, F and Schmid, K and Liu, Y and Martín-Solís, J R and Angioni, C and Pusztai, I and Fajardo, D and Mateev, D and Lerche, E and van Eester, D and Vincenzi, P and Futtersack, R and Bobkov, V and Colas, L},
  journal   = {Plasma Physics and Controlled Fusion},
  title     = {The new ITER baseline, research plan and open R\&D issues},
  year      = {2025},
  issn      = {1361-6587},
  month     = {jun},
  number    = {6},
  pages     = {065023},
  volume    = {67},
  doi       = {10.1088/1361-6587/add9c9},
  publisher = {IOP Publishing},
}

@article{pavone2019neural,
  author  = {Pavone, A. and Svensson, J. and Langenberg, A. and
             H{\"o}fel, U. and Kwak, S. and Pablant, N. and Wolf, R. C.
             and {the Wendelstein 7-X Team}},
  title   = {Neural network approximation of {Bayesian} models for
             the inference of ion and electron temperature profiles at {W7-X}},
  journal = {Plasma Physics and Controlled Fusion},
  year    = {2019},
  volume  = {61},
  number  = {7},
  pages   = {075012},
  doi     = {10.1088/1361-6587/ab1d26}
}

@article{haskey2026machine,
  author  = {Haskey, S. R. and Grierson, B. and Kim, S. K. and Chrystal, C.
             and Angulo, A. and Pratt, Q. and Jalalvand, A. and
             Linsenmayer, E. and Stagner, L. and Pablant, N. and
             Bortolon, A. and Smith, S.},
  title   = {Machine learning based spectral fitting and atomic physics
             corrections for the main ion charge exchange recombination
             spectroscopy system on the {DIII-D} tokamak (invited)},
  journal = {Review of Scientific Instruments},
  year    = {2026},
  volume  = {97},
  number  = {10},
  pages   = {103524},
  doi     = {10.1063/5.0350726}
}

@article{reinke2012xics,
  author  = {Reinke, M. L. and Podpaly, Y. A. and Bitter, M. and
             Hutchinson, I. H. and Rice, J. E. and Delgado-Aparicio, L. and
             Gao, C. and Greenwald, M. and Hill, K. and Howard, N. T. and
             Hubbard, A. and Hughes, J. W. and Pablant, N. and
             White, A. E. and Wolfe, S. M.},
  title   = {X-ray imaging crystal spectroscopy for use in plasma transport research},
  journal = {Review of Scientific Instruments},
  year    = {2012},
  volume  = {83},
  number  = {11},
  pages   = {113504},
  doi     = {10.1063/1.4758281}
}

@article{wang2011txcs,
  author  = {Wang, Fudi and Shi, Yuejiang and Zhang, Wei and Fu, Jia and
             Li, Yingying and Xu, Jingcui and Shen, Yongcai and Lu, Bo and
             Zhang, Jizong and Wan, Baonian and Lee, Sanggon and
             Bitter, Manfred and Hill, Kenneth},
  title   = {Spatially resolved measurements of temperature and rotation
             velocity from the tangential imaging {X}-ray crystal
             spectrometer on the {EAST} tokamak},
  journal = {Journal of the Korean Physical Society},
  year    = {2011},
  volume  = {59},
  number  = {4},
  pages   = {2734--2738},
  doi     = {10.3938/jkps.59.2734}
}

@article{lin2025electron,
  author  = {Lin, Zichao and Zhang, Hongming and Wang, Fudi and Fu, Jia and
             Shen, Yongcai and Dai, Shuyu and Zhao, Hailin and Ye, Kaixuan and
             Lin, Guangle and Jin, Yifei and Sun, Bo and Fu, Shengyu and
             Wen, Zixuan and Gao, Zihao and Ji, Huajian and Lyu, Bo},
  title   = {Development of a neural network-based model for electron
             temperature inference via modelled and experimental argon
             spectra measured by x-ray crystal spectrometer with an
             extension to tungsten spectra on {EAST}},
  journal = {Nuclear Fusion},
  year    = {2025},
  volume  = {65},
  number  = {11},
  pages   = {116035},
  doi     = {10.1088/1741-4326/ae130a}
}

@article{lin2023inversion,
  author  = {Lin, Zichao and Zhang, Hongming and Wang, Fudi and Bae, Cheonho and
             Fu, Jia and Jin, Yifei and Lu, Di'an and Fu, Shengyu and
             Li, Jiankang and Lyu, Bo},
  title   = {Inversion techniques to obtain local rotation velocity and
             ion temperature profiles for the x-ray crystal spectrometer on {EAST}},
  journal = {Plasma Science and Technology},
  year    = {2023},
  volume  = {25},
  number  = {9},
  pages   = {095102},
  doi     = {10.1088/2058-6272/acc503}
}

@article{lin2024prediction,
  author  = {Lin, Zichao and Zhang, Hongming and Wang, Fudi and Bae, Cheonho and
             Fu, Jia and Shen, Yongcai and Dai, Shuyu and Jin, Yifei and
             Lu, Dian and Fu, Shengyu and Ji, Huajian and Lyu, Bo},
  title   = {Prediction of plasma rotation velocity and ion temperature
             profiles in {EAST} Tokamak using artificial neural network models},
  journal = {Nuclear Fusion},
  year    = {2024},
  volume  = {64},
  number  = {10},
  pages   = {106061},
  doi     = {10.1088/1741-4326/ad73e8}
}

@techreport{dux2006strahl,
  author      = {Dux, Ralph},
  title       = {{STRAHL} User Manual},
  institution = {Max-Planck-Institut f{\"u}r Plasmaphysik},
  number      = {IPP 10/30},
  address     = {Garching, Germany},
  year        = {2006},
  url         = {https://pure.mpg.de/rest/items/item_2143869/component/file_2143868/content}
}

@article{jin2025xrsa,
  author  = {Jin, Xinyi and Cheng, Zhifeng and Zhang, Junli and Yan, Wei and
             Chen, Zhongyong and Pablant, Novimir and Gao, Lan and Lu, Dian and
             O'Mullane, Martin and Tieulent, Raphael and Barnsley, Robin},
  title   = {Advanced simulation of {ITER} core x-ray crystal spectroscopy},
  journal = {Review of Scientific Instruments},
  year    = {2025},
  volume  = {96},
  number  = {5},
  pages   = {053503},
  doi     = {10.1063/5.0253335}
}

@article{pablant2024synthetic,
  author  = {Pablant, N. A. and Cheng, Z. and O'Mullane, M. and Gao, L. and
             Barnsley, R. and Bartlett, M. N. and Bitter, M. and Bourcart, E. and
             Brown, G. V. and De Bock, M. and Delgado-Aparicio, L. F. and
             Dunn, C. and Fairchild, A. J. and Hell, N. and Hill, K. W. and
             Klabacha, J. and Kraus, F. and Lu, D. and Magesh, P. B. and
             Mishra, S. and S{\'a}nchez del R{\'i}o, M. and Tieulent, R. and
             Yakusevich, Y.},
  title   = {Results from a synthetic model of the {ITER} {XRCS-Core}
             diagnostic based on high-fidelity x-ray ray tracing},
  journal = {Review of Scientific Instruments},
  year    = {2024},
  volume  = {95},
  number  = {8},
  pages   = {083517},
  doi     = {10.1063/5.0219328}
}

@inproceedings{kingma2015adam,
  author    = {Kingma, Diederik P. and Ba, Jimmy},
  title     = {{Adam}: A method for stochastic optimization},
  booktitle = {International Conference on Learning Representations},
  year      = {2015},
  eprint    = {1412.6980},
  archivePrefix = {arXiv},
  url       = {https://arxiv.org/abs/1412.6980}
}

\end{document}